\documentclass[10pt,letterpaper]{article} 
  \usepackage{times}
  \usepackage[letterpaper,textwidth=5.5in,textheight=9in,top=1in,headheight=12pt,headsep=25pt,footskip=30pt]{geometry}
  \usepackage{natbib}
\usepackage{amsmath,amsfonts,bm}

\def\eqref#1{equation~\ref{#1}}

\def\1{\bm{1}}

\DeclareMathAlphabet{\mathsfit}{\encodingdefault}{\sfdefault}{m}{sl}
\SetMathAlphabet{\mathsfit}{bold}{\encodingdefault}{\sfdefault}{bx}{n}

\usepackage{hyperref}
\usepackage{url}
\usepackage[utf8]{inputenc} 
\usepackage[T1]{fontenc}    
\usepackage{hyperref}       
\usepackage{url}            
\usepackage{booktabs}       
\usepackage{amsfonts}       
\usepackage{nicefrac}       
\usepackage{microtype}      
\usepackage{xcolor}         
\usepackage{multirow}
\usepackage{graphicx}
\usepackage{caption}
\usepackage{subcaption}
\usepackage{longtable}
\usepackage{makecell}
\usepackage{needspace}
\usepackage{placeins}
\usepackage{amsmath}
\usepackage[title]{appendix}
\usepackage{etoc}

\DeclareMathOperator{\round}{round}

\title{RNAcoder: Tokenizing RNA Structure with Local All-Atom Autoencoders}

\author{%
    \textbf{Wissam Karroucha} \qquad \textbf{Vincent Mallet} \\[1ex]
    \normalsize Mines Paris, PSL Research University, CBIO, Paris, France \\
    \normalsize Institut Curie, PSL Research University, Paris, France \\
    \normalsize INSERM, U1331, Paris, France \\[0.5ex]
    \normalsize \texttt{vincent.mallet@minesparis.psl.eu}
  }
  \date{}

\begin{document}

\maketitle

\begin{abstract}
Tokenizing protein structures, by reconciling atomic resolution and the efficiency of coarse-grained modeling, has led to notable successes in homology search, protein design and property prediction. Extending tokenization to RNA holds great potential to capture its structural richness despite data scarcity. Yet, existing approaches overlook two key features of RNA: the centrality of base pairs and dinucleotides as building blocks, and the prevalence of chemical modifications.

We introduce RNAcoder, a modification-aware, all-atom RNA structure tokenizer. Unlike previous approaches, RNAcoder tokenizes dinucleotides and base pairs alongside single nucleotides, each through a strictly local autoencoder. Its learned tokens align with known Leontis-Westhof base-pair families{, which are never used as supervision, and compose chemical modifications additively, although trained only on flat residue labels}. Integrated into coarse-grained graphs to represent whole RNA structures, RNAcoder tokens improve performance on small-molecule binding site prediction, RNA-protein interface prediction, and ligand chemical class prediction. This tokenized representation can transfer to predicted structures, which we illustrate with an experiment on mRNA stability prediction.
Our code is available at: \url{https://github.com/wisskarrou/RNAcoder}
\end{abstract}

\setcounter{tocdepth}{-1}

\section{Introduction}
Structure tokenization aims at compressing the atomistic details of a structure into a vector representation. It has recently advanced protein representation learning by accelerating similarity searches \citep{foldseek}, opening the door to sequence-structure multimodal foundation models \citep{esm3,saprot, prosst, ism} and latent diffusion models \citep{geffner2026proteina}, and facilitating property prediction \citep{yuanProteinStructureTokenization2025}.

While these successes have focused on protein structures, ribonucleic acid (RNA) is increasingly recognized as a compelling therapeutic modality \citep{wang2025rna} and as a target for small-molecule drugs \citep{childs2022targeting, review}. Unlocking its full therapeutic potential will necessitate solving several computational tasks, including generative modeling for therapeutic RNA design, stability prediction for mRNA vaccine design, and binding affinity prediction for targeting RNA with small molecules.

Local structure tokenization holds great potential for RNA, which has scarce structural data but displays strong local regularities \citep{leontis2006building}.

These regularities emerge not only at the nucleotide level but also at the scale of \textbf{base pairs} and pairs of consecutive nucleotides in sequence (referred to as \textbf{dinucleotides}) \citep{vcerny2020unified}. Indeed, base stacking (which mostly occurs within dinucleotides) and base pairing (between nucleotides potentially far apart in sequence) are the two main driving forces of RNA folding, thus making base pairs and dinucleotides fundamental building blocks of RNA architecture. However, they have not been considered as potential tokens, as existing approaches focus on either atoms or single nucleotides.

In addition to these strong atomic-level geometric patterns, RNA nucleotides can undergo more than 180 distinct \textbf{chemical modifications} \citep{Adams2025RNome, seelam2017structural} that alter their function, contribute to pathologies \citep{barbieri2020role}, and are central to therapeutic RNA design \citep{wang2025rna}. Yet existing RNA structure tokenizers do not account for chemical modifications. 

\begin{figure}[htb]
    \centering    
    \includegraphics[width=\linewidth]{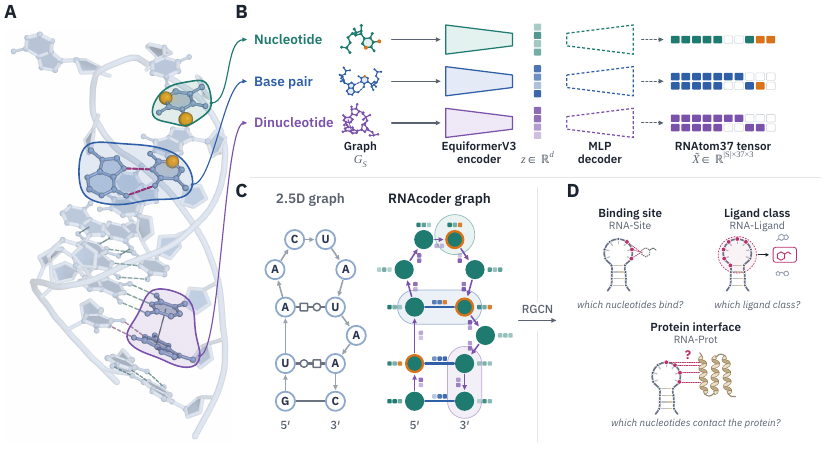}
    \caption{
    Overview of RNAcoder. 
    \textbf{A.} 3D structure of helix 69 of the \textit{E. coli} 23S rRNA (PDB \texttt{7K00}), with one example of each tokenized subunit highlighted: a nucleotide, a base pair and a stacking dinucleotide. Chemical modifications are shown in orange, and canonical base pairs as green dashes. 
    \textbf{B.} Three strictly local all-atom autoencoders each encode a subunit type (nucleotide, base pair, or dinucleotide). An SE(3)-invariant EquiformerV3 encoder maps the atom graph $G_S$ of a subunit to a token $z$, from which an MLP decoder reconstructs its RNAtom37 tensor $\tilde{X}$. The decoder is not used at inference time. Tokenizers are modification-aware.
    \textbf{C.} Downstream, the tokens serve as node and edge features of a coarse-grained graph. They replace the nucleotide identities and Leontis-Westhof edge types of the standard 2.5D graph.
    \textbf{D.} A relational graph convolutional network (RGCN) trained on this graph recovers long-range dependencies to predict RNA interactions. The tasks are prediction of small-molecule binding sites (RNA-Site) and protein interfaces (RNA-Prot) at the nucleotide level, and of the chemical class of the ligand of a binding pocket (RNA-Ligand).
    }
    \label{fig:overview}
\end{figure}

\paragraph{Main contributions} \textbf{(i)} We propose RNAcoder, a strictly local, all-atom RNA structure tokenizer extending tokenization beyond single nucleotides to RNA base pairs and dinucleotides for the first time. Moreover, it explicitly accounts for nucleotide modifications, thus addressing two major gaps in current RNA tokenization. \textbf{(ii)} We further introduce the RNAtom37 nomenclature that unifies standard and modified nucleotides into a common matrix representation, which we release as a standalone resource for modification-aware RNA structure prediction and generation. \textbf{(iii)} We show, in Section~\ref{sec:exploring}, that the latent tokens display a biologically meaningful organization, especially regarding base pairing and nucleotide modifications. \textbf{(iv)} We integrate our local RNAcoder tokens into the node and edge features of a relational graph representing whole RNAs. Replacing hand-crafted graph featurization, this novel representation bridges atomic and coarse-grained modeling. In Section~\ref{sec:tasks}, we show it consistently improves prediction performance across three tasks covering RNA-protein and RNA-small-molecule interactions. These contributions are summarized in Figure~\ref{fig:overview}.

\section{Related work}
\label{related_work}

\paragraph{Protein structure tokenizers}
Structure tokenization has mostly been explored for proteins, where it was pioneered by Foldseek \citep{foldseek}, which learns a discrete 3D alphabet at the amino acid level. The term ``token'' has since been extended to continuous embeddings \citep{slae, yuanProteinStructureTokenization2025}, and numerous tokenizers have been proposed at the level of residues \citep{prosst, esm3, bojan2026representing, ism}, whole proteins \citep{kanzi}, and conformational ensembles \citep{shiENSEMBITSAlphabetProtein2026}. 

\paragraph{Biomolecular structure tokenizers}
Beyond proteins, two cross-biomolecule tokenizers supporting RNA have been developed: Bio2token \citep{bio2token} and BiHiTo \citep{bihito}. However, both return embeddings at the atomic level and treat biomolecules as purely geometric point clouds of atoms, ignoring chemical identities. Only one RNA-specific tokenizer, RiboSphere \citep{ribosphere}, has been developed to date. However, it restricts the RNA representation to backbone atoms and optionally the base-anchoring atom (N1/N9). It therefore cannot tokenize modified nucleotides and overlooks the internal geometry of the bases. Moreover, these three tokenizers are trained on a whole-RNA reconstruction task, which is unsuited to the scarcity of RNA structural data.

\paragraph{Base-pair representations}
Base-pair geometries underlie RNA's structure, function, and interactions \citep{leontis2001geometric}. Their importance in machine learning is being increasingly emphasized: incorporating them as edge features in RNA graph representations (2.5D graphs) significantly improved prediction performance for drug affinity prediction \citep{rnamigos}, and, more recently, across a broader benchmark of tasks \citep{rnatasks}. Recent works proposed using base-pair geometries for RNA folding as an auxiliary training signal \citep{szikszai} or as a preliminary prediction objective \citep{ncbench}. However, all of these methods rely on the hand-crafted Leontis-Westhof discrete classification \citep{leontis2001geometric}, which neither accounts for edge cases such as bifurcated base pairs nor captures the degree of geometric similarity between families, especially between isosteric families \citep{isostericity}.

\paragraph{RNA structure representations}
A parallel line of research develops models taking RNA structures as input, performing various tasks, from inverse folding and model quality assessment to binding affinity prediction. Most of these models represent RNAs as nucleotide-level graphs \citep{deeprsma,multimodrlbp}, and gRNAde \citep{grnade} extends this representation to a multi-graph to capture RNA conformational flexibility. Such coarse-grained approaches abstract away nucleotide modifications and fine-grained geometric variations. Alternatively, some approaches rely on all-atom representations of RNAs \citep{harmony, dualequinet, gernabind, smartpocket}, sometimes combined with hierarchical pooling \citep{equirna}. However, all-atom graphs are more computationally expensive, and learning from such high-dimensional inputs typically requires more training data, which remains scarce for RNA structures.

\section{Tokenizing RNA structure with RNAcoder}
\label{sec:rnacoder}

\subsection{All-atom local representation of RNA}

Let $\mathcal{T}$ denote the set of named atom types present in RNA structures. The structure of an RNA residue $\mathcal{R}$ with $n_{\mathcal{R}}$ heavy atoms can be described by residue-level features $y_{\mathcal{R}} \in \mathbb{R}^k$ such as the residue type, and a set $V_{\mathcal{R}} = \{(t_j,x_j)\}_{j=1}^{n_{\mathcal{R}}} \subset \mathcal{T}\times \mathbb{R}^3$ of heavy atoms and their coordinates in a certain frame $F$. Several classic modeling challenges arise, as $n_{\mathcal{R}}$ varies across nucleotide types, atoms within a residue have no canonical ordering, and $F$ is arbitrary. Our tokenizers are trained on a reconstruction task, in the autoencoding framework, requiring inputs and outputs to be cleanly defined.

\paragraph{Graph representation} One avenue to represent $\mathcal{R}$ is to use a radius graph $G_{\mathcal{R}}=(V_{\mathcal{R}}, E_{\mathcal{R}})$, where edges are formed between nodes closer than a threshold $\tau$ (5 \AA{} in our experiments). Node features encode \textit{atomic elements} and coordinates. Graphs naturally accommodate variable sizes and permutation-invariance of the atoms. Furthermore, the output of an SE(3)-invariant neural network on a geometric graph is independent of the frame $F$ in which its coordinates are expressed. As a consequence, graph representations are well-suited as input representations of our autoencoders. However, a graph does not constitute a convenient decoder target.

\paragraph{Tensor representation} Conversely, tensor representations of atomic coordinates are well suited as reconstruction targets for the decoder. However, tensors do not intrinsically encode size-variability, permutation-invariance, and frame-invariance of RNA residues. We address these gaps by introducing a canonical nomenclature of atoms along with local frames.

\paragraph{RNAtom37 nomenclature} To enable tensor representation of RNA subunits, we introduce a canonical, fixed-size mapping of RNA atoms, inspired by the Atom37 nomenclature introduced for proteins by \citet{jumperHighlyAccurateProtein2021}. We map all atoms to one of 37 potential heavy-atom slots such that structurally analogous atoms across nucleotide types are mapped to the same slot. The nomenclature was constructed by manual inspection of the most frequent modified nucleotide types in experimental structures and is provided in full in Appendix \ref{app:rnatom37}. Slots are indexed from 0 to 36. Beyond RNAcoder, RNAtom37 could serve as a modification-aware target for RNA structure prediction and generation models.

Formally, let $\mathcal{T}_{\mathcal{R}} \subset \mathcal{T}$ denote the set of atom types present in residue $\mathcal{R}$. The RNAtom37 nomenclature defines an injective mapping $h_{\mathcal{R}}: \mathcal{T}_{\mathcal{R}} \to \{0, \dots, 36\}$ assigning indices to atoms, thereby ordering and stacking the atoms of $V_{\mathcal{R}}$ into canonical vectors $(A_{\mathcal{R}}, X_{\mathcal{R}}) \in \mathcal{T}^{n_{\mathcal{R}}} \times \mathbb{R}^{n_{\mathcal{R}} \times 3}$. This correspondence is encoded by a canonical selection matrix $\mathbf{S}_{\mathcal{R}} \in \{0, 1\}^{n_{\mathcal{R}} \times 37}$, where entry $(j, k)$ is $1$ if $h_{\mathcal{R}}$ maps the $j$-th atom to slot $k$, and $0$ otherwise. Using $\mathbf{S}_{\mathcal{R}}$, the variable-sized coordinate matrix $X_{\mathcal{R}}$ is lifted into a fixed-size target tensor $\tilde{X}_{\mathcal{R}} = \mathbf{S}_{\mathcal{R}}^\top X_{\mathcal{R}} \in \mathbb{R}^{37 \times 3}$, which places atomic coordinates in their designated slots and zero-fills unoccupied ones. This fixed-dimensional representation $\tilde{X}_{\mathcal{R}}$ serves as a uniform target space for decoding, while left-multiplication of a predicted tensor $\hat{X}_{\mathcal{R}} \in \mathbb{R}^{37 \times 3}$ by $\mathbf{S}_{\mathcal{R}}$ extracts the coordinates of the atoms physically present in $\mathcal{R}$.

\paragraph{Local frame construction and tensor representation}
To remove dependence on the arbitrary global frame $F$, we choose a canonical residue frame $F_{\mathcal{R}}$ centered at the phosphorus atom $P_i$. Its basis is generated by successive cross products: the primary axis follows the backbone direction $\overrightarrow{\mathrm{P}_i\mathrm{P}_{i+1}}$, the secondary axis is orthogonal to both the backbone direction and $\overrightarrow{\mathrm{P}_i\mathrm{C1}'_i}$, and the third lies in the plane spanned by the backbone direction and $\overrightarrow{\mathrm{P}_i\mathrm{C1}'_i}$, orthogonal to the backbone, completing a right-handed system.
By using RNAtom37 and expressing atom coordinates in $F_{\mathcal{R}}$, the residue geometry is unambiguously represented by its canonical target tensor $\tilde{X}_{\mathcal{R}} \in \mathbb{R}^{37 \times 3}$.
In addition, we introduce a base-centric frame $BF_{\mathcal{R}}$ centered at the base-anchoring atom (slot 13 of RNAtom37), with axes normal to the base plane and along the Watson-Crick edge. Details about the frame constructions are provided in Appendix \ref{app:frames}.

\paragraph{Representing pairs} We naturally extend this construction to represent pairs $(\mathcal{R}_1, \mathcal{R}_2)$ of nucleotides (base pairs or dinucleotides). While dinucleotides are ordered by sequence order, we impose no canonical order on base pairs; each pair is encoded in both directions, yielding directed tokens. We construct our graph representation on $V_{\mathcal{R}_1} \cup V_{\mathcal{R}_2}$ and add a binary nucleotide membership indicator as a node feature to distinguish the atoms of each nucleotide. For the tensor construction, we use the reference frame $F_{\mathcal{R}_1}$ for dinucleotides, and the base-centric frame $BF_{\mathcal{R}_1}$ in the case of base pairs. The tensors of the two residues are then stacked.

For notational convenience, we define an RNA subunit $\mathcal{S}$ to be a single nucleotide or a pair of nucleotides, and denote as $|\mathcal{S}|$ the number of nucleotides it is composed of.

\subsection{Autoencoder architecture}

The encoder $f_{\theta}$ is parameterized as an SE(3)-invariant graph neural network, mapping $G_{\mathcal{S}}$ to a latent representation $\mathbf{z}\in \mathbb{R}^d$ (we chose $d=32$ for residues and $d=64$ for base pairs and dinucleotides). The decoder $g_{\phi}$ is a simple multi-layer perceptron, mapping the latent representation $\mathbf{z}$ to a tuple $(\hat{y}, \hat{X},\hat{A}) \in \mathbb{R}^{|\mathcal{S}|\times k} \times \mathbb{R}^{|\mathcal{S}|\times 37 \times 3} \times \mathbb{R}^{|\mathcal{S}| \times 37 \times (|\mathcal{T}|+1)}$, corresponding to residue type prediction ($\hat{y}$) and reconstruction of atomic coordinates ($\hat{X}$) and atom types ($\hat{A}$). Full architectural details are provided in Appendix \ref{app:autoencoder_architecture}. 

We opt for an invariant graph encoder because encoding a graph and decoding a tensor encourages geometric reasoning instead of copying. Moreover, at inference time, this representation generalizes to nucleotides with any chemical modification or missing atom, and without requiring a fixed atom vocabulary or local frame alignment. We choose EquiformerV3 \citep{equiformerv3} for its strong performance across several molecular benchmarks. Moreover, its ability to model many-body interactions through spherical harmonics and SwiGLU-$S^2$ activations is well-suited to RNA, whose base stacking interactions strongly involve aromatic rings.

\subsection{Training}

\paragraph{Training loss}
The autoencoders are trained on a combination of three objectives. The \textbf{residue type} objective $\mathcal{L}_{\text{res}}$ is a hierarchical cross-entropy over the 23 residue types: to compensate for the scarcity of modified nucleotides, the decoder first predicts A, C, G, U or ``modified'', then the modified subtype (Appendix~\ref{app:losses}). 

The \textbf{coordinate reconstruction} objective is a mean squared error computed exclusively over present atoms by projecting the RNAtom37 predictions via the selection matrix $\mathbf{S}_{\mathcal{R}}$:
\begin{equation}
    \mathcal{L}_{\text{coords}} = \frac{1}{3\sum\limits_{\mathcal{R}\in \mathcal{S}} n_{\mathcal{R}}} 
    \sum_{\mathcal{R}\in \mathcal{S}} \|X_{\mathcal{R}} - \mathbf{S}_{\mathcal{R}} \hat{X}_{\mathcal{R}}\|_F^2.
\end{equation}

To regularize atomic-level chemical representations in the latent space, we further include an \textbf{atom identity} reconstruction term across all 37 slots. While not required for reconstruction, since residue identity and atomic coordinates fully specify the chemical structure, it reinforces chemical awareness:
\begin{equation}
    \mathcal{L}_{\text{atom}} = \frac{1}{|\mathcal{S}| \cdot 37} 
    \sum_{\mathcal{R}\in \mathcal{S}} \mathrm{CE}(\tilde{A}_{\mathcal{R}}, \hat{A}_{\mathcal{R}}),
\end{equation}
where CE denotes the cross-entropy loss, $\tilde{A}_{\mathcal{R}} = \mathbf{S}_{\mathcal{R}}^\top A_{\mathcal{R}} \in (\mathcal{T} \cup \{\emptyset\})^{37}$ embeds the true atom types into their designated canonical slots and assigns a null token $\emptyset$ to unoccupied positions, and $\hat{A}_{\mathcal{R}} \in \mathbb{R}^{37 \times (|\mathcal{T}| + 1)}$ denotes the predicted class logits. These losses are combined with weights $(w_{\text{res}}, w_{\text{coords}}, w_{\text{atom}}) = (0.1, 1.0, 0.1)$ into a reconstruction loss $\mathcal{L}_{\text{recon}}$:
\begin{equation}
    \mathcal{L}_{\text{recon}} = 
          w_{\text{res}}\, \mathcal{L}_{\text{res}}
        + w_{\text{coords}}\, \mathcal{L}_{\text{coords}}
        + w_{\text{atom}}\, \mathcal{L}_{\text{atom}}.
\end{equation}

\paragraph{Training data} We train on the non-redundant subset of RNA structures from the Protein Data Bank (PDB) introduced by \citet{leontis2012nonredundant}. To compensate for the overrepresentation of canonical base pairs in the dataset, we subsample base pairs belonging to frequent Leontis-Westhof families, drawing inspiration from the word2vec subsampling strategy for frequent words \citep{mikolov2013distributed}. Similarly, we subsample nucleotides and dinucleotides based on their secondary structure context (details in Appendix \ref{app:word2vec}). Each epoch draws a fresh subsample (316{,}188 nucleotides or dinucleotides and 343{,}478 base pairs) from training splits of 1{,}741{,}532 and 1{,}323{,}282 samples, respectively. Details about training datasets are provided in Appendix \ref{app:training_datasets} and about training hyperparameters in Appendix \ref{app:hyperparameters}.

\subsection{Reconstruction results} 
\label{reconstruction_results}

On the held-out set with no RNA overlap, the autoencoders achieve strong performance on coordinate reconstruction (with balanced RMSD ranging from $0.153$\,\AA{} down to $0.060$\,\AA{}; balanced means balanced per Leontis-Westhof families for base pairs and per secondary context for dinucleotides and nucleotides), atom type recovery, and residue type and modification subtype prediction, including on the rarest base-pair geometries and structural contexts (see Table \ref{tab:reconstruction-main} and Appendix \ref{app:reconstruction-performance}). 
Visualizations of reconstructed nucleotides, base pairs, and dinucleotides are provided in Figure \ref{fig:reconstruction} and, more extensively, in Appendix \ref{app:reconstruction-performance}.

\begin{table}[htb]
\caption{Test-set reconstruction metrics for the three autoencoders. Geometric reconstruction is evaluated using balanced RMSD (\AA), defined as the mean of the per-Leontis-Westhof-family RMSDs for the base-pair encoder, and as the mean of the per-secondary-structure-context RMSDs (hairpin, junction, stem…) for the residue and dinucleotide encoders.
Chemical reconstruction is reported as balanced accuracy (\%).}
\label{tab:reconstruction-main}
\small
\centering
\setlength{\tabcolsep}{5pt}
\begin{tabular}{@{}lccccc@{}}
\toprule
Model & \makecell{Geometric\\reconstruction} & \makecell{Atom\\type} & \makecell{Residue\\type} & \makecell{Broad\\residue type} & \makecell{Modification\\subtype} \\
\midrule
Residue (lat.\ 32)      & 0.153 & 97.7\% & 96.0\% & 99.97\% & 95.3\% \\
Dinucleotide (lat.\ 64) & 0.115 & 95.6\% & 97.6\% & 99.96\% & 91.8\% \\
Base pair (lat.\ 64)    & 0.060 & 93.0\% & 95.4\% & 99.91\% & 83.6\% \\
\bottomrule
\end{tabular}
\end{table}


\begin{figure}[htb]
    \centering    
    \includegraphics[width=\linewidth]{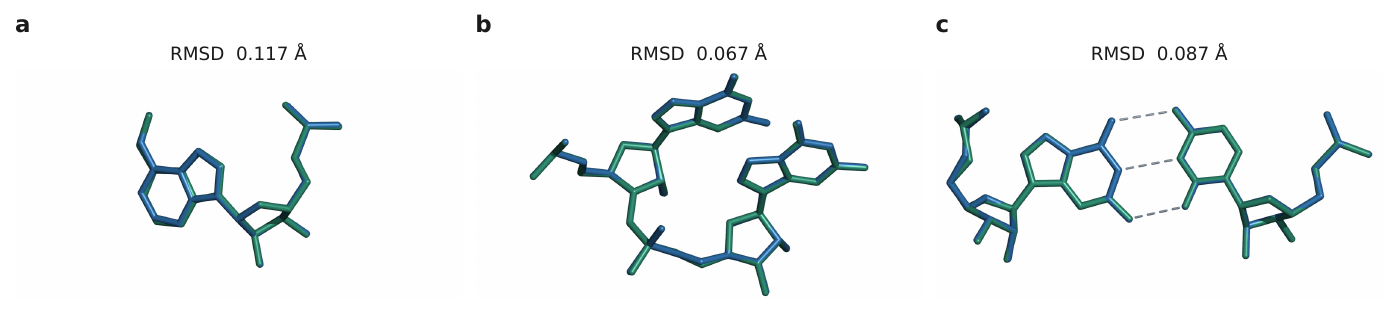}
    \caption{Comparisons between experimental structures (green) and RNAcoder reconstructions (blue) of a modified nucleotide, a dinucleotide, and a base pair.}
    \label{fig:reconstruction}
\end{figure}

\section{Exploring learned token spaces}
\label{sec:exploring}
\subsection{Base pair tokens encode structural families and isostericity}
\begin{figure}[htb]
\centering    
\includegraphics[width=\linewidth]{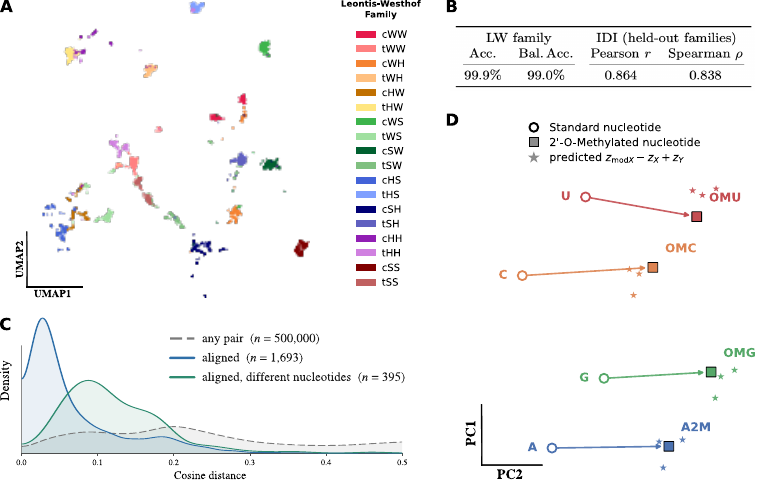}
\caption{
\textbf{A. }UMAP projection of base-pair embeddings, colored by Leontis-Westhof family.
\textbf{B. }Linear-probe decodability of RNAcoder base-pair tokens.
\textbf{C. }Distribution of cosine distances between pairs of RNAcoder tokens of base pairs that are either randomly picked (gray), evolutionarily aligned (blue), or evolutionarily aligned with different nucleotide types because of mutations (green).
\textbf{D. }PCA projection of the residue-token centroids of the four standard
nucleotides (circles) and of their 2$'$-O-methylated forms (squares); arrows show the
methylation offset $\mathrm{Emb}(X^m) - \mathrm{Emb}(X)$. Stars show the analogy vectors
$v = \mathrm{Emb}(X^m) - \mathrm{Emb}(X) + \mathrm{Emb}(Y)$ for all $X \neq Y$, colored
by their expected target $Y^m$ (blue: A2M, orange: OMC, green: OMG, red: OMU), with
three stars per target, one per source nucleotide $X$.}
    \label{fig:exploring}
\end{figure}

{To validate their biological relevance, we first check that Leontis-Westhof families can be recovered by a linear probe trained on RNAcoder tokens. This is the case with 99.0\% balanced accuracy (Figure \ref{fig:exploring}B), which confirms the tokens did not lose the crucial information of Leontis-Westhof families \citep{leontis2001geometric} in the autoencoding process. Moreover, a UMAP projection of the base pair embeddings (Figure \ref{fig:exploring}A) shows that base pair tokens cluster by Leontis-Westhof families without any supervision on these categories. We further quantify how Leontis-Westhof families structure the latent space in Appendix \ref{app:interpretability:lw}.}

Another key concept of RNA base pairs is isostericity: base pairs sharing specific geometric features are more likely to substitute for one another across evolution. A linear probe trained on the concatenation of RNAcoder tokens of two base pairs and tested on base pairs from Leontis-Westhof families never seen during probe training obtains a Pearson's r of 0.864 and a Spearman $\rho$ of 0.838 with the ground-truth isodiscrepancy index (IDI) \citep{isostericity} between these two base pairs, which quantifies isostericity (Figure \ref{fig:exploring}B).
As a direct measure of our ability to capture evolutionary invariants, we use an evolutionary alignment of base pairs coming from conserved ribosomal RNAs of two distinct bacteria: \textit{Thermus thermophilus} and \textit{Escherichia coli} \citep{isostericity}. We consider three types of base-pair pairs: (i) any-vs-any, (ii) base pairs that are evolutionarily aligned, and (iii) base pairs that are evolutionarily aligned but whose nucleotide identities have mutated. We compare the cosine distances between RNAcoder tokens for each scenario (Figure \ref{fig:exploring}C) and show that aligned base pairs have more similar tokens than randomly sampled pairs (AUC = 0.90, 95\% CI [0.89, 0.90], bootstrap over base pairs), including when their nucleotide identities differ (AUC = 0.80, [0.79, 0.81]). This suggests that RNAcoder tokens could help machine learning models identify structure--function relationships that are conserved across mutations.

\subsection{Residue tokens carry the semantics of chemical modifications} 
Learned embeddings were shown to have arithmetic properties in natural language processing \citep{mikolov2013distributed} and image generation \citep{radford2016unsupervised}. A well-known example is the word2vec arithmetic ``King'' $-$ ``Man'' $+$ ``Woman'' resulting in a vector close to the embedding of the word ``Queen'' \citep{mikolov2013linguistic}. Here, we propose a similar experiment for nucleotide chemical modifications in the residue token space. Full details are provided in Appendix \ref{app:interpretability:compositionality}.

For any nucleotide type $X$, let $\mathrm{Emb}(X)$ denote the centroid of the embeddings of nucleotides of type $X$. For any nucleotide types $X$ and $Y$ and chemical modification $m$ such that $X^m$ and $Y^m$ belong to RNAtom37-supported modified nucleotides, we compare $\mathrm{Emb}(X^m) - \mathrm{Emb}(X) + \mathrm{Emb}(Y)$ to $\mathrm{Emb}(Z)$ for all standard and modified nucleotides $Z$. 
For 2$'$-O- and C5-methylation, the nearest neighbor (in terms of cosine distance) is $\mathrm{Emb}(Y^m)$; for N1-methylation, this holds once syn and anti conformations are separated (see Appendix \ref{app:interpretability:compositionality}). Figure~\ref{fig:exploring}D provides further evidence that RNAcoder learned the notion of 2$'$-O-methylation without any explicit supervision on this notion.

\section{Integrating local RNAcoder tokens in RNA tasks}
\label{sec:tasks}

\subsection{RNA tasks addressed} 

Having established the relevance of RNAcoder tokens at a local level, we now aim to assess their relevance as local features for tasks at the whole RNA level. The RNAglib package \citep{rnatasks} recently proposed a benchmark on experimental RNA structures. We use three tasks from this benchmark, described briefly below and in more detail in Appendix \ref{app:downstream-tasks:technical_details:datasets}. 

Predicting the location of small-molecule binding sites on RNA structure is a key step in structure-based drug design. The \textbf{RNA-Site} task is a nucleotide-level binary classification task: for each nucleotide of an input RNA, the model predicts whether the nucleotide belongs to a small-molecule binding site. This dataset holds 137 non-redundant RNA structures. Once such a pocket is identified, the \textbf{RNA-Ligand} task is a multiclass classification task that predicts which ligand group is most likely to bind to an RNA pocket, with {136 non-redundant pockets split at the RNA-molecule level}. The last task focuses on RNA-protein interactions, which underpin numerous biological functions. RNAglib's \textbf{RNA-Prot} task aims at predicting whether each nucleotide of an input RNA belongs to a protein interface. This dataset comprises 852 RNAs.

\subsection{RNA representations and models}

These experiments aim at assessing the relevance of RNAcoder tokens as graph features. Therefore, we benchmark \textbf{RNAcoder graphs} against alternative RNA graph representations, while keeping the downstream graph neural network architecture fixed: all graph representations are processed by a Relational Graph Convolution Network (RGCN) \citep{rgcn}. An extensive description of model architectures is provided in Appendix \ref{app:gnn:training}.

\paragraph{RNA representations} The baseline representation is the \textbf{2.5D graph}, which was shown to perform the best on an RNA structure-oriented benchmark \citep{rnatasks}. The nodes of this coarse-grained graph are featurized with nucleotide identities and its directed edges encode base pairs and backbone connections. Edges are split into 20 discrete edge types: 18 corresponding to directed Leontis-Westhof families for base pair edges and two for the directions of the backbone. 2.5D graphs hold a strong biological and sparsity prior, particularly meaningful for low-data tasks like ours.

We compare these to \textbf{RNAcoder graphs} obtained by replacing the hand-crafted categories of 2.5D graphs with RNAcoder tokens. RNAcoder residue tokens are used as node features. The 18 base pair edge types are collapsed into one, with base-pair tokens as features. The two edge types corresponding to backbone directions are kept separate. Forward backbone edges $e^{5'\rightarrow 3'}_{ij}$ are featurized with dinucleotide tokens $h^{dn}_{ij}$. Since our encoder was trained only on the forward direction, we set $h^{dn}_{ji}=h^{dn}_{ij}$ and let the different edge types encode directionality.

We benchmark against the only other RNA-specific nucleotide-level tokenizer, \textbf{RiboSphere} \citep{ribosphere}, and against \textbf{BiHiTo}, which is additionally trained on protein structures. Notably, both are trained on a global reconstruction objective, unlike ours. We integrate their tokens into graphs that carry RiboSphere's tokens or the mean pooling of BiHiTo's tokens (as BiHiTo is an atom-level tokenizer) as node features, three edge types corresponding to base pairs and the two backbone directions, and no edge features.

\subsection{Tokenized graphs are strong representations for downstream tasks}

\paragraph{Results}

Compared to the hand-crafted features of 2.5D graphs, our local tokens result in a consistent mean performance improvement across tasks (Table~\ref{tab:rnacoder_benchmark}; see Appendix \ref{app:downstream-tasks:family} for the breakdown of the results by RNA type).

Compared to tokens trained on full structures, the picture is more nuanced. RNAcoder outperforms BiHiTo and RiboSphere on protein interface prediction (RNA-Prot) and ligand chemical class prediction (RNA-Ligand), most clearly on AUC. On ligand pocket understanding (RNA-Site), pretrained global encoders have the upper hand. We postulate that this might stem from their stronger ability to integrate the complex coordinated geometry of a site, especially to capture the centrality of each region. Motivated by this insight, we explore a hybrid graph, with BiHiTo tokens as node features and RNAcoder as edge features. The performance of this approach combines their advantages and results in the highest mean performance on RNA-Site in both AUC and balanced accuracy.

\begin{table}[htbp]
\centering
\caption{Benchmark results on downstream tasks: small molecule binding site prediction (RNA-Site), protein interface prediction (RNA-Prot), and ligand chemical class prediction (RNA-Ligand). Results are reported as follows: mean $\pm$ standard deviation across 5 seeds. \vspace{-0.85em}
}
\label{tab:rnacoder_benchmark}
\small
\setlength{\tabcolsep}{4pt}
\begin{tabular}{lcccccc}
\toprule
& \multicolumn{2}{c}{RNA-Site} & \multicolumn{2}{c}{RNA-Prot} & \multicolumn{2}{c}{RNA-Ligand} \\
\cmidrule(lr){2-3} \cmidrule(lr){4-5} \cmidrule(lr){6-7}
& \makecell{Balanced\\accuracy (\%)} & AUC (\%) & \makecell{Balanced\\accuracy (\%)} & AUC (\%) & \makecell{Balanced\\accuracy (\%)} & AUC (\%) \\
\midrule
2.5D graph (GCN)  & 70.2 $\pm$ 0.8 & 75.5 $\pm$ 1.2 & 57.4 $\pm$ 0.7 & 59.6 $\pm$ 0.9 & {55.8 $\pm$ 8.1} & {74.0 $\pm$ 4.2} \\
2.5D graph (RGCN) & 70.1 $\pm$ 0.9 & 74.6 $\pm$ 2.0 & 60.4 $\pm$ 0.7 & 64.1 $\pm$ 0.6 & \underline{59.5 $\pm$ 4.7} & {73.5 $\pm$ 2.8} \\
RiboSphere        & 74.1 $\pm$ 1.2 & 80.8 $\pm$ 1.5 & 60.6 $\pm$ 0.7 & 65.2 $\pm$ 0.8 & {42.9 $\pm$ 10.9} & {66.9 $\pm$ 8.1} \\
BiHiTo        & \underline{75.3 $\pm$ 1.1} & \underline{81.4 $\pm$ 0.5} & 60.0 $\pm$ 0.7 & 63.9 $\pm$ 0.9 & {35.8 $\pm$ 5.6} & {61.8 $\pm$ 9.0} \vspace{0.6em}\\
RNAcoder          & 71.0 $\pm$ 0.8 & 78.9 $\pm$ 1.0 & \textbf{65.6 $\pm$ 0.4} & \textbf{70.5 $\pm$ 0.3} & {\textbf{61.9 $\pm$ 5.9}} & {\textbf{91.2 $\pm$ 1.8}} \\
BiHiTo + RNAcoder     & {\textbf{76.1 $\pm$ 1.8}} & {\textbf{83.1 $\pm$ 1.4}} & \underline{63.9 $\pm$ 0.8} & \underline{68.8 $\pm$ 1.1} & {54.4 $\pm$ 7.1} & \underline{76.2 $\pm$ 6.3} \\
\bottomrule
\end{tabular}
\end{table}

\paragraph{Ablation study}

{We report the effect of model design choices on the downstream performance of RNAcoder tokens in Table \ref{tab:rnacoder_ablations2}. Details about feature engineering used for these controls are provided in Appendix \ref{app:gnn:ablations}.

\begin{table}[t]
\centering
\caption{Ablation study. We ablate several components of RNAcoder's design: the SE(3)-invariant encoder (replaced with a Transformer), the base-pair and dinucleotide tokens (replaced with Leontis-Westhof discrete categories or NtC/3DNA parameters), the use of learned tokens (replaced with handcrafted geometric descriptors), and the use of autoencoders.}
\label{tab:rnacoder_ablations2}
\resizebox{\textwidth}{!}{%
\begin{tabular}{lcccccc}
\toprule
 & \multicolumn{2}{c}{RNA-Site} & \multicolumn{2}{c}{RNA-Prot} & \multicolumn{2}{c}{RNA-Ligand} \\
\cmidrule(lr){2-3} \cmidrule(lr){4-5} \cmidrule(lr){6-7}
 & Bal. acc. (\%) & AUC (\%) & Bal. acc. (\%) & AUC (\%) & Bal. acc. (\%) & AUC (\%) \\
\midrule
RNAcoder (full) & 71.0 $\pm$ 0.8 & 78.9 $\pm$ 1.0 & \textbf{65.6 $\pm$ 0.4} & \textbf{70.5 $\pm$ 0.3} & 61.9 $\pm$ 5.9 & \textbf{91.2 $\pm$ 1.8} \\
\midrule
\textit{no SE(3)-invariant encoder (Transformer)} & 65.7 $\pm$ 1.0 & 72.1 $\pm$ 2.2 & 63.9 $\pm$ 0.9 & 68.3 $\pm$ 0.8 & \textbf{71.7 $\pm$ 4.4} & 89.3 $\pm$ 3.7 \\

\textit{no base-pair/dinucleotide features (no edge features)} & 69.6 $\pm$ 1.2 & 74.8 $\pm$ 1.7 & 63.7 $\pm$ 0.6 & 68.8 $\pm$ 0.6 & 39.6 $\pm$ 5.2 & 57.2 $\pm$ 8.2 \\
\textit{no base-pair/dinucleotide tokens (LW edges)} & 69.0 $\pm$ 2.6 & 74.8 $\pm$ 3.1 & 65.1 $\pm$ 0.5 & 69.9 $\pm$ 0.6 & 54.7 $\pm$ 5.6 & 80.9 $\pm$ 6.0 \\
\textit{no base-pair/dinucleotide tokens (NtC/3DNA edges)} & 69.2 $\pm$ 1.3 & 75.6 $\pm$ 2.1 & 65.0 $\pm$ 0.4 & 69.6 $\pm$ 0.6 & 60.6 $\pm$ 5.1 & 82.5 $\pm$ 4.5 \\
\textit{no learned tokens (Geometric descriptors)} & 68.6 $\pm$ 2.2 & 74.6 $\pm$ 1.9 & 64.7 $\pm$ 0.7 & 69.9 $\pm$ 0.9 & 60.8 $\pm$ 7.4 & 85.8 $\pm$ 2.5 \\
VAE & 69.8 $\pm$ 1.0 & 76.1 $\pm$ 1.4 & 64.9 $\pm$ 0.4 & 70.4 $\pm$ 0.9 & 59.4 $\pm$ 4.4 & 77.3 $\pm$ 6.2 \\
VQ-VAE & \textbf{72.5 $\pm$ 1.5} & \textbf{80.2 $\pm$ 1.2} & 65.4 $\pm$ 0.5 & 69.9 $\pm$ 0.5 & 69.4 $\pm$ 3.8 & 86.6 $\pm$ 2.8 \\
FSQ & 71.2 $\pm$ 1.5 & 78.3 $\pm$ 1.4 & 63.9 $\pm$ 0.7 & 68.7 $\pm$ 0.8 & 54.3 $\pm$ 11.5 & 77.1 $\pm$ 5.9 \\
\bottomrule
\end{tabular}%
}
\end{table}

We first test the impact of using base-pair and dinucleotide features against using no edge features at all (\textit{no edge features}), using Leontis-Westhof families and backbone direction (\textit{LW edges}), and using 3DNA base-pair parameters \citep{3dna} and NtC (diNucleotide Conformer) classes \citep{vcerny2020unified} as edge features (\textit{3DNA/NtC edges}). Incorporating base-pair and dinucleotide features in addition to single residue tokens contributes to performance gains across the three tasks. We attribute this gap to the fact that base pairing and stacking patterns, which directly influence RNA interactions \citep{hermann1999non}, are more straightforward to infer at the scale of base pairs and dinucleotides than at the scale of individual nucleotides. Among models leveraging base-pair and dinucleotide features, RNAcoder outperforms baselines using expert-based (LW edges) or geometric (3DNA/NtC edges and Geometric descriptors) features on RNA-Site and RNA-Ligand. On RNA-Prot, RNAcoder still leads but all four models are close. This suggests that the learned base-pair and dinucleotide tokens add value beyond base-pair and dinucleotide annotations and continuous geometry, mostly on the tasks with the two smaller datasets, for which pretraining might be more decisive. 

The ablation study also highlights the importance of the equivariant design of the encoder, which provides an improvement over the non-equivariant transformer across the three tasks in AUC. This could be explained by the less trivial nature of the reconstruction task (the equivariant graph neural network reconstructs the coordinates from interatomic distances and directions, not from the coordinates themselves).

We also benchmarked the deterministic autoencoder design against generative formulations: the Variational Autoencoder (VAE), and the discrete Vector-Quantized Variational Autoencoder (VQ-VAE) \citep{vqvae} and Finite Scalar Quantization (FSQ) \citep{fsq}. While VAE generally underperforms, the results of the quantized tokenizers are more mixed: on RNA-Site, VQ-VAE outperforms the classical autoencoder in both metrics and FSQ in balanced accuracy only, while both are outperformed on RNA-Prot and RNA-Ligand in AUC.

{
\subsection{Extension to predicted structures}
As experimentally determined structures remain scarce, extending RNAcoder to predicted structures represents an important direction to make our methods widely applicable. 
However, base-pair annotations, on which both our base-pair tokens and 2.5D graphs rely, are unreliable for predicted structures. We therefore introduce a base-pair-annotation-free variant of RNAcoder, which we refer to as its \textit{predicted-structure mode}. Its graph keeps the backbone edges but replaces the base-pair edges relying on FR3D \citep{fr3d} annotations with \textit{nucleotide-pair} edges, linking any two non-consecutive nucleotides that have at least one pair of heavy atoms closer than 4\,\AA{}. These edges are featurized by a dedicated autoencoder, trained on the same structures as the three others. We also experimented with training encoders on a dataset mixing experimental and predicted structures, and report results of this experiment in Appendix \ref{app:gnn:pred_structures:train_pred_structures}.

To test this RNAcoder variant on predicted structures of unbound RNAs, we folded each RNA of the RNA-Site dataset without its ligand using Boltz-2 \citep{boltz2}, and trained and tested the models on a version of the RNA-Site dataset in which all train, validation and test holo experimental structures were replaced by the RNA-only predicted structures.
We compare it to baselines built using the same backbone- and distance-based graph construction, also trained, validated and tested on the predicted-structure RNA-Site dataset: an RGCN carrying the nucleotide identities and Gaussian Radial Basis Function encodings of distances between nucleotides, and an RGCN carrying BiHiTo embeddings as node features. RNAcoder obtains the best results (see Table \ref{tab:boltz_trainpred_rna_site}). Details about the experimental settings are provided in Appendix \ref{app:gnn:pred_structures:rna_site}.} 
\begin{table}[t]
\centering
\small
\setlength{\tabcolsep}{4.5pt}
\begin{minipage}[t]{0.49\linewidth}
\centering
\caption{RNA-Site with training, selection and testing on Boltz-2 predicted structures.}
\label{tab:boltz_trainpred_rna_site}
\begin{tabular}{lcc}
\toprule
Model & Bal. acc. (\%) & AUC (\%) \\
\midrule
One-hot $+$ dist.\ RBF & 62.1 $\pm$ 1.3 & 67.9 $\pm$ 1.4 \\
BiHiTo & 60.2 $\pm$ 2.2 & 65.3 $\pm$ 1.6 \\
RNAcoder & \textbf{68.1 $\pm$ 1.4} & \textbf{73.9 $\pm$ 1.8} \\
\bottomrule
\end{tabular}
\end{minipage}\hfill
\begin{minipage}[t]{0.49\linewidth}
\centering
\caption{COVID degradation prediction, test Mean Column-wise Root Mean Squared Error (MCRMSE) over 5 seeds.}
\label{tab:harmony_comparison_covid}
\begin{tabular}{lc}
\toprule
Model & MCRMSE \\
\midrule
RNA-FM & 0.591 $\pm$ 0.081 \\
SpliceBERT & 0.588 $\pm$ 0.077 \\
ChebNet (best in \citealp{beyondsequence}) & 0.279 $\pm$ 0.007 \\
HARMONY & 0.271 $\pm$ 0.003 \\
\midrule
HARMONY-RNAcoder (ours) & \textbf{0.257 $\pm$ 0.009} \\
\bottomrule
\end{tabular}
\end{minipage}
\end{table}

However, as the RNAs of the RNA-Site dataset have experimental structures, some of them are probably part of Boltz's training set. We therefore also benchmarked on a dataset made of predicted structures of RNAs with no experimentally determined structure. We chose the COVID task, a nucleotide-level degradation prediction task introduced in the \textit{Beyond Sequence} benchmark \citep{beyondsequence}, building on the OpenVaccine dataset \citep{openvaccine} to which 3D structures predicted by RhoFold \citep{rhofold} were added. 

The current state-of-the-art model on this benchmark is HARMONY \citep{harmony}, a multimodal model integrating a Transformer on RNA sequence, a ChebNet on the secondary structure predicted by EternaFold \citep{eternafold}, and an EGNN on the 3D predicted structure.

We built a multimodal model similar to HARMONY in which the 3D EGNN is replaced by RNAcoder (in its predicted-structure mode), which we denote HARMONY-RNAcoder (further details about its architecture are provided in Appendix \ref{app:gnn:pred_structures:harmonycoder}). We trained this model on the COVID task and report our results in Table \ref{tab:harmony_comparison_covid}. This model beats the best published result on the COVID dataset, achieving 0.257 MCRMSE (against 0.271 for HARMONY). These encouraging results pave the way for a broader application of RNAcoder to RNAs lacking experimentally determined structures.

\section{Conclusion}
We introduced RNAcoder, a tokenizer of RNA structure producing tokens for three subunits: nucleotides, base pairs, and dinucleotides. Along the way, we proposed the RNAtom37 nomenclature handling chemical modifications, frame alignments for each subunit and a dataset for future tokenizer developments.

RNAcoder tokens display a meaningful organization regarding base pair geometry and chemical modifications. Moreover, RNAcoder tokens transfer effectively to downstream prediction tasks directly related to RNA interactions: RNA-small-molecule binding site prediction, RNA-protein interface prediction, and ligand chemical class prediction. RNAcoder's innovative strategy of tokenizing base pairs and dinucleotides in addition to individual nucleotides enables performance gains across these tasks. This opens the door to the integration of RNAcoder embeddings into a wider array of graph neural networks for RNA structure-based predictions.

Beyond property prediction, RNAcoder tokens could transfer more broadly, serving as descriptors or as regression targets in their own right. As base-pair geometry prediction is drawing renewed attention in the RNA folding community, RNAcoder could serve as an auxiliary or pretraining regression target for RNA folding.

Furthermore, as ongoing initiatives \citep{Adams2025RNome} are establishing a comprehensive mapping of RNA modifications, unveiling unknown modifications and further investigating their effects, we anticipate a growing need for deep learning models capable of taking into account nucleotide modifications. The RNAtom37 nomenclature could serve as a modification-aware reconstruction objective for RNA structure prediction or generation models, while RNAcoder offers a ready-to-use solution to tokenize modified nucleotides and embed them in graph neural networks, which could help investigate the functional impact of these modifications.





\section*{Reproducibility statement}

To ensure full reproducibility of our work, we make our code available at: \url{https://github.com/wisskarrou/RNAcoder}. We use seeds, which are provided in our repository (generally 5 seeds per experiment) in order to ease reproducibility. We further report the hyperparameters retained for the experiments performed in our paper, especially in Appendices \ref{app:autoencoder_architecture} and \ref{app:gnn:training}.

Key data processing steps are extensively detailed, such as the local frame construction (Section \ref{sec:rnacoder} and Appendix \ref{app:frames}) and the mapping of RNA atoms to a common nomenclature (Appendix \ref{app:rnatom37}).

\section*{Acknowledgments}
V.M. is supported by a Junior Springboard Prairie program, funded by the ANR project ANR-23-IACL-0008. W.K. is supported by Fondation pour la Recherche Médicale (FRM) with the following grant number: ECO202406019160.
This project was provided with AI computing and storage resources by GENCI at IDRIS thanks to the grant 2026-AD010315435R2 on the supercomputer Jean Zay's V100 and H100 partitions.

\bibliography{bibliography}
\bibliographystyle{plainnat}

\pagebreak

\begin{appendices}
\addtocontents{toc}{\protect\setcounter{tocdepth}{3}}

\subsection*{Appendix}
In this Appendix, we first provide details about the tokenization process. We describe the RNAtom37 unified nomenclature of standard and chemically modified nucleotides in \ref{app:rnatom37} and the local coordinate systems used for the reconstruction task in \ref{app:frames}. In \ref{app:tokenizers_training_details}, we provide mostly technical details about how the tokenizers were trained. 

In Appendix \ref{app:interpretability}, we give the methodology and extensive results of the experiments aiming at exploring the latent spaces, both the base-pair and nucleotide latent spaces.

Appendix \ref{app:downstream-tasks} is devoted to the evaluation of RNAcoder on downstream tasks. After some technical details regarding the training of the downstream graph neural networks (\ref{app:downstream-tasks:technical_details}), we provide a breakdown of RNAcoder's performance by RNA type (\ref{app:downstream-tasks:family}). Finally, we discuss RNAcoder's extension to predicted structures (\ref{app:gnn:pred_structures}). In particular, we present the results of additional experiments in which we trained RNAcoder on datasets mixing experimental and predicted structures to see whether learning on predicted structures is able to improve downstream performance and transferability of learned representations to predicted structures (\ref{app:gnn:pred_structures:train_pred_structures}).

\etocsettocstyle{}{}
\tableofcontents

\etocdepthtag.toc{appendix}
\section{RNAcoder tokens}

\subsection{RNAtom37 nomenclature}
\label{app:rnatom37}

RNAtom37 represents each RNA residue as a fixed-length array of 37 atom
slots (PDB heavy-atom name, or empty), analogous to Atom37 for proteins.
Slots 0--10 and 12 form the sugar-phosphate backbone and are identical
across all 23 residue types; slot 11
holds a 2$'$-O-methyl substituent when present, slot 13 the glycosidic-bond
atom, and slots 14--36 the base and any modification-specific substituents,
tabulated separately for purine-derived and pyrimidine-derived residues.

This nomenclature is motivated by the need to map RNA atomic coordinates and identities to tensors, especially to make them suitable reconstruction targets.

The task is further complicated by the fact that atoms occupying structurally analogous positions (e.g., the N1 in pyrimidines, N9 in purines, and C5 in pseudouridine) have distinct names in the PDB. Conversely, from one modified nucleotide type to another, some atoms can have the same name in the PDB despite occupying completely different positions in the nucleotide (e.g., CM2).

\begin{figure}[htbp]
    \centering    
    \includegraphics[width=\linewidth]{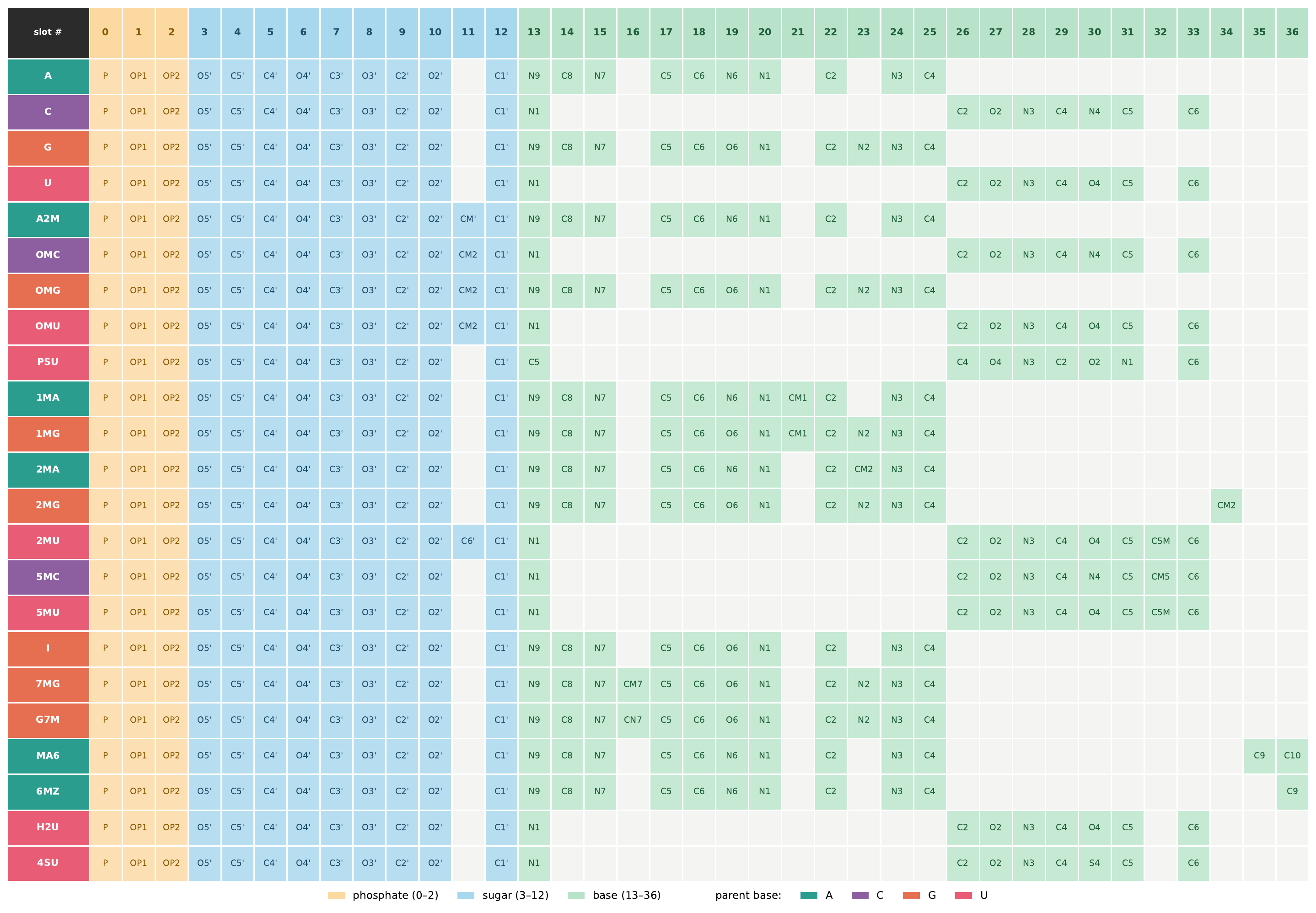}
    \caption{Full RNAtom37 nomenclature}
    \label{sup:fig:rnatom37}
\end{figure}
\FloatBarrier

\subsection{Construction of local coordinate systems}
\label{app:frames}

In the following, we denote the atom occupying the $k$-th position of RNAtom37 in residue $i$ with $A_i^k$. Denoting atoms using this notation has the advantage of being robust to chemical modifications which might swap the atomic types among positions.

We define the local coordinate systems in the following way:
\begin{itemize}
\item \textbf{Nucleotides and dinucleotides: backbone-centric frame.} For a residue i (or a dinucleotide between residues i and i+1), the origin of the frame is the phosphorus atom ($P_i$). 
    \begin{itemize}
        \item We denote the vector following the direction of the backbone $\overrightarrow{P_iP_{i+1}}$ as $\mathbf{n_i}$, and its normalized version as $\mathbf{z_i}=\frac{\mathbf{n_i}}{\|\mathbf{n_i}\|}$.
        \item Then we denote the vector pointing towards the base as $\mathbf{t_i}$. In detail, we define $\mathbf{t_i}=\frac{\overrightarrow{P_i{C_1'}_i}}{\|\overrightarrow{P_i{C_1'}_i}\|}$.
        \item Then we define $\mathbf{u_i}=\frac{\mathbf{z_i}\times\mathbf{t_i}}{\|\mathbf{z_i}\times\mathbf{t_i}\|}$.
        \item Finally, we define $\mathbf{v_i}=\mathbf{z_i}\times\mathbf{u_i}$, which lies in the plane spanned by $\mathbf{z_i}$ and $\mathbf{t_i}$, orthogonal to $\mathbf{z_i}$.
    \end{itemize}
    Finally, $\mathbf{u_i}$, $\mathbf{v_i}$, and $\mathbf{z_i}$ form the orthonormal, right-handed basis of residue i's local coordinate system.
    \item \textbf{Base pairs: base-centric frame.} For a base pair $BP_{ij}$ between residues $i$ and $j$, the origin of the frame is $A_i^{13}$ (the base-anchoring atom, usually N1/N9 atom). 
    \begin{itemize}
        \item We denote the unit normal to the base plane of residue i pointing to the ``top'' face of the base as $\mathbf{n_i}$, and set $\mathbf{z_i}=\mathbf{n_i}$ (already of unit norm). In detail, we compute the normal by singular value decomposition of the centered coordinates of the six ring atoms shared by all bases (N1, C2, N3, C4, C5, C6). We then flip its sign if needed so that it has a positive dot product with $\overrightarrow{A_i^{24}A_i^{22}}\times\overrightarrow{A_i^{24}A_i^{25}}$ for purines (usually $\overrightarrow{{N_3}_i{C_2}_i}\times\overrightarrow{{N_3}_i{C_4}_i}$), or with $\overrightarrow{A_i^{13}A_i^{26}}\times\overrightarrow{A_i^{13}A_i^{33}}$ for pyrimidines (usually $\overrightarrow{{N_1}_i{C_2}_i}\times\overrightarrow{{N_1}_i{C_6}_i}$), which defines the top face. 
    
        \item Then we denote the vector pointing in the direction of the Watson-Crick (WC) edge \citep{leontis2001geometric} of the base as $\mathbf{t_i}$. In detail, we define $\mathbf{t_i}=\frac{\overrightarrow{A_i^{13}A_i^{20}}}{\|\overrightarrow{A_i^{13}A_i^{20}}\|}$ for purines (usually equal to $\frac{\overrightarrow{{N_9}_i{N_1}_i}}{\|\overrightarrow{{N_9}_i{N_1}_i}\|}$) or $\mathbf{t_i}=\frac{\overrightarrow{A_i^{33}A_i^{28}}}{\|\overrightarrow{A_i^{33}A_i^{28}}\|}$ for pyrimidines (usually equal to $\frac{\overrightarrow{{C_6}_i{N_3}_i}}{\|\overrightarrow{{C_6}_i{N_3}_i}\|}$)
        \item Then we define $\mathbf{u_i}=\frac{\mathbf{z_i}\times\mathbf{t_i}}{\|\mathbf{z_i}\times\mathbf{t_i}\|}$.
        \item Finally, we define $\mathbf{v_i}=\mathbf{z_i}\times\mathbf{u_i}$, which lies in the base plane, orthogonal to $\mathbf{u_i}$.
    \end{itemize}
    Finally, $\mathbf{u_i}$, $\mathbf{v_i}$, and $\mathbf{z_i}$ form the orthonormal, right-handed basis of residue i's local coordinate system.
\end{itemize}

\subsection{Details on the training of the tokenizers}
\label{app:tokenizers_training_details}
\subsubsection{Architecture}
\label{app:autoencoder_architecture}
All three autoencoders (residue, base pair, dinucleotide) share the same three-stage architecture: an encoder (EquiformerV3 or Transformer), a bottleneck (the identity for the plain autoencoder,
see Appendix~\ref{app:losses} for VAE, VQ-VAE and FSQ), and an MLP decoder. We explored latent dimensions $D\in\{8,16,32,64\}$ and retained $D=32$ for the residue encoder and $D=64$ for the base-pair and dinucleotide encoders. Table~\ref{tab:architecture_dims} summarizes the hyperparameters of the autoencoders.

\begin{table}[t]
\centering
\small
\resizebox{\textwidth}{!}{%
\begin{tabular}{lcc}
\toprule
 & EquiformerV3 encoder & Transformer encoder \\
\midrule
Input tokens / nodes & resolved heavy atoms ($|\mathcal{V}|$) & $N\times37$ RNAtom37 slots (masked) \\
Atom input features & element, residue membership & element, position, residue one-hot \\
Graph & $d_{uv}<5$\,\AA{} & fully connected (attention) \\
Number of layers $T$ & 3 & 3 \\
Width & $C=D$ channels, $L=2$, $M=1$ & $d_a=32$, $d=128$ \\
Attention heads & 2 ($C_h=32$, $C_\alpha=16$, $C_v=8$) & 4 ($d_k=32$) \\
FFN hidden width & $C_f=64$ (gated SwiGLU on sphere grid) & $d_{\text{ff}}=256$ (GELU) \\
Radial basis / edge channels & 64 Gaussians / 128 & -- \\
Readout & mean pool of $\ell=0$ features & masked mean pool + linear $d\to D$ \\
Latent dimension $D$ & \multicolumn{2}{c}{8, 16, 32, 64 (retained: 32 residues, 64 base pairs and dinucleotides)} \\
\midrule
Encoder parameters ($N=1$, $D=32$) & 0.89\,M & 0.41\,M \\
Encoder parameters ($N=2$, $D=64$) & 1.33\,M & 0.42\,M \\
\midrule
Decoder & \multicolumn{2}{c}{4 MLP heads, hidden width $h=64$, GELU; 0.12\,M ($N=1$, $D=32$) / 0.24\,M parameters ($N=2$, $D=64$)} \\
\bottomrule
\end{tabular}
}
\caption{Architecture dimensions of the autoencoders. $N$: number of residues per sample; $D$:
latent dimension. Parameter counts are those of the trained checkpoints for the retained latent
dimensions (plain autoencoder framework).}
\label{tab:architecture_dims}
\end{table}

\subsubsection{Training losses}
\label{app:losses}
\paragraph{Reconstruction loss.} Let $n \in \{1, \dots, N\}$ index the residue(s) of a sample
($N=1$ for the single-residue autoencoder, $N=2$ for the base-pair and dinucleotide autoencoders),
$a \in \{0, \dots, 36\}$ index the RNAtom37 atom slot within a residue, and $m_{n,a} \in \{0,1\}$
be the ground-truth occupancy mask (1 if residue $n$ has an atom at slot $a$). 

\emph{Coordinate loss.} $\mathcal{L}_{\text{coords}}$ is the mean squared error between predicted and
ground-truth atomic coordinates, restricted to occupied slots:
\begin{equation}
    \mathcal{L}_{\text{coords}} = \frac{\sum_{n,a,c} m_{n,a} \left(\hat{x}_{n,a,c} - x_{n,a,c}\right)^2}
        {3 \sum_{n,a} m_{n,a}}, \qquad c \in \{x, y, z\}.
\end{equation}

\emph{Atom type loss.} $\mathcal{L}_{\text{atom}}$ is the cross-entropy of the
predicted atom type distribution against the ground-truth atom type class at every RNAtom37 slot of
every residue, over a $41$-way vocabulary that includes a dedicated ``empty slot'' class for
positions unoccupied by that residue's type:
\begin{equation}
    \mathcal{L}_{\text{atom}} = \frac{1}{N \cdot 37} \sum_{n,a} \ell\!\left(\hat{p}_{n,a}(\cdot),\, y^{\text{atom}}_{n,a}\right).
\end{equation}

\emph{Residue-type loss.} $\mathcal{L}_{\text{res}}$ is a hierarchical negative log-likelihood over
the $23$ residue-type classes (the four canonical bases $\{A, C, G, U\}$ plus $19$ modified-residue
subclasses). The model predicts a $5$-way broad distribution
$P_{\text{broad}} \in \{A, C, G, U, \text{modified}\}$ and, conditionally, a $19$-way distribution
$P_{\text{mod}}(j \mid \text{modified})$ over modified-residue subclasses, so that
\begin{equation}
    P(y = \text{A/C/G/U}) = P_{\text{broad}}(\text{A/C/G/U}), \qquad
    P(y = \text{mod}_j) = P_{\text{broad}}(\text{modified}) \cdot P_{\text{mod}}(j \mid \text{modified}),
\end{equation}
\begin{equation}
    \mathcal{L}_{\text{res}} = \frac{1}{N} \sum_n \ell\!\left(P(y_n = \cdot),\, y^{\text{res}}_n\right).
\end{equation}

\paragraph{Bottleneck regularization.} The encoder output $z_e$ is passed through one of four
bottlenecks before decoding, each contributing its own $\mathcal{L}_{\text{bottleneck}}$ and weight
schedule $\lambda(t)$:

\begin{itemize}
    \item \textbf{Autoencoder.} $z_e$ is passed through unchanged; $\mathcal{L}_{\text{bottleneck}} = 0$.

    \item \textbf{VAE.} $z_e$ parameterizes a diagonal-Gaussian posterior
    $q(z \mid x) = \mathcal{N}(\mu, \operatorname{diag}(\sigma^2))$, sampled via the
    reparameterization trick during training. The bottleneck loss is the KL divergence to a standard
    normal prior, summed over the $D$ latent dimensions and averaged over the batch:
    \begin{equation}
        \mathcal{L}_{\text{KL}} = \frac{1}{2} \sum_{d=1}^{D} \left(\mu_d^2 + \sigma_d^2 - 1 - \log \sigma_d^2\right).
    \end{equation}
    It enters the total loss at weight $\lambda(t) = w_{\text{KL}} \cdot \min\!\left(1, \frac{t+1}{T_{\text{warmup}}}\right)$,
    linearly warmed up from $0$ to $w_{\text{KL}}$ (default $10^{-4}$) over $T_{\text{warmup}}$ epochs
    (no warmup by default).

    \item \textbf{VQ-VAE.} $z_e$ is projected to a quantization space, split into $G$ groups
    (independent codebooks), and each group is replaced by its nearest entry $z_q$ in a learned
    codebook. The bottleneck loss is the commitment loss, pulling the encoder toward its selected
    code,
    \begin{equation}
        \mathcal{L}_{\text{commit}} = \left\lVert z_e - \operatorname{sg}[z_q] \right\rVert_2^2,
    \end{equation}
    where $\operatorname{sg}[\cdot]$ denotes the stop-gradient operator, weighted by a commitment
    cost $\beta$ (default $0.25$). When the codebook is updated by exponential moving average of its
    assignments (default), this is the entire bottleneck loss, entering the total at weight
    $\lambda(t) = 1$:
    \begin{equation}
        \mathcal{L}_{\text{VQ}} = \beta\, \mathcal{L}_{\text{commit}}.
    \end{equation}
    When EMA updates are disabled, the codebook entries are instead learned parameters trained by an
    additional codebook loss $\mathcal{L}_{\text{codebook}} = \lVert z_q - \operatorname{sg}[z_e] \rVert_2^2$,
    giving $\mathcal{L}_{\text{VQ}} = \beta\, \mathcal{L}_{\text{commit}} + \mathcal{L}_{\text{codebook}}$.
    Gradients flow from the decoder back to the encoder through the quantization step via a
    straight-through estimator.

    \item \textbf{FSQ.} $z_e$ is projected to a small number of scalar channels, each independently
    bounded and rounded to a fixed integer grid (a straight-through estimator again carries the
    gradient through rounding). Because every grid point is reachable by construction, FSQ requires
    no auxiliary loss to shape the discrete space: $\mathcal{L}_{\text{bottleneck}} = 0$, so
    $\mathcal{L}_{\text{total}} = \mathcal{L}_{\text{recon}}$ exactly.
\end{itemize}

\subsubsection{Sampling strategy and connection with word2vec}
\label{app:word2vec}
Word2vec \citep{mikolov2013distributed} proposes an undersampling strategy for frequent words. We draw inspiration from it to design an undersampling strategy for frequent base pair geometric families and frequent secondary structure elements.

In word2vec, the probability of discarding an instance of a word $c$ is given by $1-\sqrt{\frac{t}{f_c}}$, where $t$ is a hyperparameter defining the frequency threshold from which one wants to undersample and $f_c$ is the frequency of the word $c$. Therefore, the probability for an instance of word $c$ of being sampled should be $\sqrt{\frac{t}{f_c}}$. The total number of samples to draw from class $c$ should then be $\operatorname{round}\left(\sqrt{\frac{t}{f_c}}\cdot N_c\right)$.

In our case, we proceed in two phases: we keep all RNA subunits containing modified nucleotides (Phase 1) and then sample the subunits containing nonmodified nucleotides only following the above sampling strategy. Therefore, the number of nonmodified sampled subunits $\tilde{N}_c^{\text{non-mod}}$ should satisfy
\begin{equation*}
  N_c^{\text{modified}} + \tilde{N}_c^{\text{non-mod}} = \operatorname{round}\left(\sqrt{\frac{t}{f_c}}\cdot N_c\right),
\end{equation*}
yielding:
\begin{align*}
  \tilde{N}_c^{\text{non-mod}} &= \operatorname{round}\left(\sqrt{\frac{t}{f_c}}\cdot N_c\right) - N_c^{\text{modified}} \\
  &= \operatorname{round}\left(\sqrt{\frac{tN_{\text{total}}}{N_c}}\cdot N_c\right) - N_c^{\text{modified}} \\
  &= \operatorname{round}\left(\sqrt{t N_c N_{\text{total}}}\right) - N_c^{\text{modified}}.
\end{align*}
We apply the same kind of subsampling for dinucleotides and individual nucleotides, based on the secondary structure element of belonging instead of the base-pair families. Since dinucleotides and nucleotides located within a stem are more monotonous and therefore easier to reconstruct, we apply to them a difficulty factor of 0.5, that is to say that the quota of dinucleotides/nucleotides that are part of a stem to be sampled is divided by 2 compared to the value it would get using the standard word2vec-style undersampling.

\subsubsection{Training datasets}
\label{app:training_datasets}
We detail below the numbers of samples in our training datasets for residues, base pairs, and dinucleotides, along with their breakdown by Leontis-Westhof families for base pairs, and secondary structure context for nucleotides and dinucleotides. We used RNAglib \citep{rnaglib} for dataset preparation, FR3D \citep{fr3d} for base-pair family annotations and Forgi \citep{forgi} for secondary element annotations.

\begin{table}[htbp]
\centering
\caption{Overview statistics of the three RNAcoder autoencoder training datasets (5\,\AA{} threshold, RNAglib non-redundant structure set): RNA-structure and pair counts by split, share of chemically modified nucleotides, and the per-epoch training-set size after stratified quota subsampling (train split only; val/test are used unsubsampled).}
\label{tab:dataset_overview}
\small
\resizebox{\textwidth}{!}{%
\begin{tabular}{lccc}
\toprule
 & Residues & Base pairs & Dinucleotides \\
\midrule
RNAs (total / train / val / test)      & 3{,}098 / 2{,}170 / 309 / 619 & 2{,}310 / 1{,}617 / 231 / 462 & 3{,}098 / 2{,}170 / 309 / 619 \\
Total                            & 2{,}734{,}538 & 2{,}013{,}248 & 2{,}734{,}538 \\
Train split                      & 1{,}741{,}532 & 1{,}323{,}282 & 1{,}741{,}532 \\
Val split                        & 321{,}978  & 211{,}978  & 321{,}978 \\
Test split                       & 671{,}028  & 477{,}988  & 671{,}028 \\
Containing modified nucleotides, total (\%)   & 26{,}632 (1.0\%) & 18{,}850 (0.9\%) & 26{,}632 (1.0\%) \\
Containing modified nucleotides, train (\%)   & 11{,}529 (0.7\%) & 9{,}804 (0.7\%)  & 11{,}529 (0.7\%) \\
Distinct classes ($n$)                  & 6 secondary elements & 18 LW families & 6 secondary elements \\
Epoch size after subsampling (train)    & 316{,}188 & 343{,}478 & 316{,}188 \\
Epoch reduction vs.\ full train split   & $-$81.8\% & $-$74.0\% & $-$81.8\% \\
\bottomrule
\end{tabular}
}
\end{table}

\begin{table}[htbp]
\centering
\caption{Base-pair training set, by Leontis-Westhof (LW) family, before and after word2vec-inspired stratified quota subsampling ($t=10^{-2}$). "Modified" = pairs containing a chemically modified nucleotide, always kept (phase 1); "Quota (non-mod.)" = phase-2 draw size for canonical-nucleotide pairs of that family, $\round(\sqrt{tN_cN_{total}})-N^{modified}_c$, capped at $[0, N_c - N^{modified}_c]$; "Post-subsampling" = Modified + Quota, i.e.\ the family's expected count in one training epoch. Mirrored families (e.g., tWH/tHW) can differ slightly in count: a pair is encoded only in the directions for which the base-centric frame of the first nucleotide can be built, which requires its frame atoms to be resolved.}
\label{tab:base_pairs_subsampling}
\small
\begin{tabular}{lrrrrrr}
\toprule
LW family & \multicolumn{2}{c}{Pre-subsampling (train)} & Modified & Quota (non-mod.) & \multicolumn{2}{c}{Post-subsampling} \\
 & $n$ & \% of train & $n$ & $n$ & $n$ & \% of epoch \\
\midrule
cWW & 996{,}228 & 75.3\% & 6{,}944 & 107{,}873 & 114{,}817 & 33.4\% \\
tSS & 49{,}916  & 3.8\%  & 508  & 25{,}193 & 25{,}701 & 7.5\% \\
cSS & 49{,}337  & 3.7\%  & 292  & 25{,}259 & 25{,}551 & 7.4\% \\
tSH & 37{,}332  & 2.8\%  & 111  & 22{,}115 & 22{,}226 & 6.5\% \\
tHS & 37{,}332  & 2.8\%  & 111  & 22{,}115 & 22{,}226 & 6.5\% \\
tWH & 27{,}595  & 2.1\%  & 523  & 18{,}586 & 19{,}109 & 5.6\% \\
tHW & 27{,}594  & 2.1\%  & 523  & 18{,}586 & 19{,}109 & 5.6\% \\
tWW & 17{,}944  & 1.4\%  & 116  & 15{,}293 & 15{,}409 & 4.5\% \\
tHH & 14{,}550  & 1.1\%  & 62   & 13{,}814 & 13{,}876 & 4.0\% \\
cSW & 11{,}656  & 0.9\%  & 77   & 11{,}579 & 11{,}656 & 3.4\% \\
cWS & 11{,}656  & 0.9\%  & 77   & 11{,}579 & 11{,}656 & 3.4\% \\
cWH & 8{,}968   & 0.7\%  & 68   & 8{,}900  & 8{,}968  & 2.6\% \\
cHW & 8{,}958   & 0.7\%  & 68   & 8{,}890  & 8{,}958  & 2.6\% \\
tWS & 8{,}747   & 0.7\%  & 140  & 8{,}607  & 8{,}747  & 2.5\% \\
tSW & 8{,}747   & 0.7\%  & 140  & 8{,}607  & 8{,}747  & 2.5\% \\
cHS & 2{,}974   & 0.2\%  & 22   & 2{,}952  & 2{,}974  & 0.9\% \\
cSH & 2{,}974   & 0.2\%  & 22   & 2{,}952  & 2{,}974  & 0.9\% \\
cHH & 774     & 0.1\%  & 0    & 774    & 774    & 0.2\% \\
\midrule
Total & 1{,}323{,}282 & 100.0\% & 9{,}804 & 333{,}674 & 343{,}478 & 100.0\% \\
\bottomrule
\end{tabular}
\end{table}

\begin{table}[t]
\centering
\caption{Residue training set, by secondary structure element, before and after subsampling ($t=10^{-2}$). "Stem" additionally carries the extra $\times 0.5$ stem-difficulty multiplier before the modified-count subtraction, on top of the word2vec frequency penalty. "Unclassified" = residues with no annotated secondary structure element ($\sim$0.1\% of the train split): its 29 modified-nucleotide residues are still guaranteed every epoch via phase 1; its 1{,}720 non-modified residues are excluded from every quota and never drawn. Column definitions otherwise as in Table~\ref{tab:base_pairs_subsampling}.}
\label{tab:residues_subsampling}
\small
\begin{tabular}{lrrrrrr}
\toprule
Secondary element & \multicolumn{2}{c}{Pre-subsampling (train)} & Modified & Quota (non-mod.) & \multicolumn{2}{c}{Post-subsampling} \\
 & $n$ & \% of train & $n$ & $n$ & $n$ & \% of epoch \\
\midrule
Stem              & 711{,}598 & 40.9\% & 2{,}891 & 52{,}771 & 55{,}662 & 17.6\% \\
Junction          & 373{,}511 & 21.4\% & 3{,}382 & 77{,}270 & 80{,}652 & 25.5\% \\
Internal loop     & 343{,}142 & 19.7\% & 2{,}114 & 75{,}190 & 77{,}304 & 24.4\% \\
Hairpin           & 273{,}896 & 15.7\% & 2{,}963 & 66{,}102 & 69{,}065 & 21.8\% \\
Five-prime end    & 25{,}045  & 1.4\%  & 105   & 20{,}780 & 20{,}885 & 6.6\% \\
Three-prime end   & 12{,}591  & 0.7\%  & 45    & 12{,}546 & 12{,}591 & 4.0\% \\
Unclassified (excl.) & 1{,}749 & 0.1\% & 29 & 0 & 29 & 0.0\% \\
\midrule
Total             & 1{,}741{,}532 & 100.0\% & 11{,}529 & 304{,}659 & 316{,}188 & 100.0\% \\
\bottomrule
\end{tabular}
\end{table}

\begin{table}[t]
\centering
\caption{Dinucleotide training set, by secondary structure element of the 5$'$ residue, before and after subsampling. Numerically identical to Table~\ref{tab:residues_subsampling}: both datasets are built from the same underlying $5'\to3'$ backbone (B35) edges of the RNAglib graph -- residues take the edge's 5$'$ node, dinucleotides take the edge itself -- so they share the same RNA-level train/val/test split and the same per-class counts. Column definitions as in Table~\ref{tab:base_pairs_subsampling}.}
\label{tab:backbone_subsampling}
\small
\begin{tabular}{lrrrrrr}
\toprule
Secondary element & \multicolumn{2}{c}{Pre-subsampling (train)} & Modified & Quota (non-mod.) & \multicolumn{2}{c}{Post-subsampling} \\
 & $n$ & \% of train & $n$ & $n$ & $n$ & \% of epoch \\
\midrule
Stem              & 711{,}598 & 40.9\% & 2{,}891 & 52{,}771 & 55{,}662 & 17.6\% \\
Junction          & 373{,}511 & 21.4\% & 3{,}382 & 77{,}270 & 80{,}652 & 25.5\% \\
Internal loop     & 343{,}142 & 19.7\% & 2{,}114 & 75{,}190 & 77{,}304 & 24.4\% \\
Hairpin           & 273{,}896 & 15.7\% & 2{,}963 & 66{,}102 & 69{,}065 & 21.8\% \\
Five-prime end    & 25{,}045  & 1.4\%  & 105   & 20{,}780 & 20{,}885 & 6.6\% \\
Three-prime end   & 12{,}591  & 0.7\%  & 45    & 12{,}546 & 12{,}591 & 4.0\% \\
Unclassified (excl.) & 1{,}749 & 0.1\% & 29 & 0 & 29 & 0.0\% \\
\midrule
Total             & 1{,}741{,}532 & 100.0\% & 11{,}529 & 304{,}659 & 316{,}188 & 100.0\% \\
\bottomrule
\end{tabular}
\end{table}

{We report in Table \ref{tab:training_data_rna_type} the breakdown of the training data of the nucleotide encoder by RNA type. The distribution is nearly identical for the dinucleotide and the base-pair encoders. rRNAs, while not dominating the RNA units, heavily dominate the sampled subunits because of their huge length.}

\begin{table}[t]
\centering
\caption{Training data of the residue encoder per RNA type.}
\label{tab:training_data_rna_type}

\begin{tabular}{lrr}
\toprule
RNA type & \% of train RNAs & \% of draws \\
\midrule
rRNA & 26.21 & 86.33 \\
synthetic oligonucleotide (< 40 nt) & 33.52 & 3.27 \\
tRNA & 11.37 & 3.26 \\
unclassified & 10.73 & 2.13 \\
mRNA & 5.55 & 0.84 \\
CRISPR RNA & 2.10 & 0.70 \\
snRNA & 2.22 & 0.65 \\
riboswitch & 2.03 & 0.62 \\
viral RNA & 2.18 & 0.58 \\
self-splicing intron & 0.54 & 0.43 \\
ribozyme & 0.90 & 0.25 \\
RNase P/MRP & 0.32 & 0.20 \\
SRP RNA & 0.42 & 0.14 \\
bacterial sRNA & 0.29 & 0.13 \\
tmRNA & 0.17 & 0.12 \\
aptamer & 0.44 & 0.10 \\
snoRNA/scaRNA & 0.20 & 0.08 \\
other cis-regulatory & 0.34 & 0.08 \\
other Rfam gene & 0.24 & 0.07 \\
miRNA & 0.20 & 0.03 \\
lncRNA & 0.02 & 0.00 \\
\bottomrule
\end{tabular}
\end{table}

{We hypothesize that this overrepresentation of rRNAs does not need to be corrected as the units we consider (nucleotides, dinucleotides, base pairs) form a language shared by all RNA types. We check empirically that this overrepresentation does not negatively affect the training by breaking down the reconstruction performance of the autoencoder by RNA types. Reconstruction error is not lowest on rRNA despite its dominance in training: its median RMSD (0.110 / 0.043 / 0.055 Å) lies within the range of the other types, and several types (bacterial sRNA, other Rfam genes, riboswitches) are reconstructed as well or better on base pairs and dinucleotides. Table \ref{tab:rmsd_by_rna_type} reports the median per-sample RMSD (Å) over the full test split of each encoder; test RNA chains are counted in the nucleotide encoder's split.}
\begin{table}[t]
\centering
\caption{Median per-sample test reconstruction RMSD (\AA) per RNA type; types with fewer than 1{,}000 test nucleotides are pooled.}
\label{tab:rmsd_by_rna_type}
\resizebox{\textwidth}{!}{%
\begin{tabular}{lrrrr}
\toprule
RNA type & test RNA chains & Nucleotide & Base pair & Dinucleotide \\
\midrule
all & 1442 & 0.111 & 0.043 & 0.055 \\
bacterial sRNA & 12 & 0.094 & 0.039 & 0.047 \\
other Rfam gene & 7 & 0.109 & 0.035 & 0.040 \\
rRNA (86\% of training draws) & 438 & 0.110 & 0.043 & 0.055 \\
riboswitch & 14 & 0.116 & 0.037 & 0.048 \\
self-splicing intron & 6 & 0.125 & 0.042 & 0.062 \\
synthetic oligonucleotide (< 40 nt) & 228 & 0.127 & 0.039 & 0.058 \\
CRISPR RNA & 56 & 0.127 & 0.037 & 0.061 \\
tRNA & 203 & 0.127 & 0.051 & 0.064 \\
viral RNA & 24 & 0.134 & 0.047 & 0.065 \\
unclassified & 313 & 0.137 & 0.042 & 0.064 \\
snRNA & 29 & 0.144 & 0.049 & 0.072 \\
mRNA & 94 & 0.151 & 0.047 & 0.101 \\
other types (pooled) & 18 & 0.099 & 0.037 & 0.049 \\
\bottomrule
\end{tabular}
}
\end{table}

\FloatBarrier

\subsubsection{Training hyperparameters}
\label{app:hyperparameters}

The three autoencoders reported in the main results were trained with
an identical protocol and the same optimization hyperparameters.

Optimization used AdamW (PyTorch defaults: $\beta=(0.9,0.999)$,
$\epsilon=10^{-8}$, weight decay $10^{-2}$) with an initial learning
rate of $10^{-3}$, reduced on plateau (factor
0.1, patience 5 epochs, monitored on the total validation loss) and a batch
size of 128. Training ran for up to 100 epochs with early stopping on the
total validation loss (patience 10 epochs, minimum improvement
$\Delta=10^{-4}$); the checkpoint with the lowest validation loss was kept
for evaluation and embedding extraction. In practice all three runs
triggered early stopping well before the 100-epoch cap, with best
validation loss reached at epoch 42 (dinucleotides), 54 (base pairs), and 53
(residues).

We apply a PDB ID-ordered split. This ensures no RNA overlap occurs between the train, validation, and test splits, ensuring no data leakage, especially for base pairs and dinucleotides that might share some nucleotides. We did not use structure-based or family-based splitting as our objective is a strictly local reconstruction objective. Train/validation/test proportions are 70/10/20. Residues and dinucleotides share one split. Because the base-pair dataset covers fewer entries, its train/validation boundary falls later, so 83 of its training entries lie in the residue validation set. No encoder's training entries appear in any encoder's test set.

\FloatBarrier
\subsection{Reconstruction performance of the autoencoders}
\label{app:reconstruction-performance}

This appendix details the reconstruction quality of the three autoencoders used throughout the
paper: the single-residue autoencoder, the dinucleotide
autoencoder, and the base-pair autoencoder. All three use the EquiformerV3 encoder over a $5$\,\AA{}
atom-neighborhood graph and are trained with latent dimensionality $32$ for the single-residue model and $64$ for the
dinucleotide and base-pair models. All metrics below are computed
on the held-out test split at each model's best-validation-loss checkpoint.

\paragraph{Reconstruction quality by structural context and base-pair geometry.}
Tables~\ref{tab:reconstruction-context} and~\ref{tab:reconstruction-lw} break the coordinate RMSD
down by, respectively, the secondary structure context of the residue (stem, hairpin, internal
loop, junction, and the two chain termini) and
the Leontis-Westhof geometric family of the pair (used for the base-pair autoencoder).

\begin{table}[htb]
\centering
\caption{Test-set RMSD (\AA) by structural context, for the residue and dinucleotide autoencoders.}
\label{tab:reconstruction-context}
\begin{tabular}{@{}lcc@{}}
\toprule
\textbf{Structural context} & \textbf{Residue (lat.\ 32)} & \textbf{Dinucleotide (lat.\ 64)} \\
\midrule
Five-prime end  & 0.198 & 0.100 \\
Hairpin         & 0.170 & 0.106 \\
Internal loop   & 0.132 & 0.100 \\
Junction        & 0.138 & 0.110 \\
Stem            & 0.099 & 0.042 \\
Three-prime end & 0.182 & 0.230 \\
\bottomrule
\end{tabular}
\end{table}

\begin{table}[htb]
\centering
\caption{Test-set RMSD (\AA) by Leontis-Westhof geometric family, for the base-pair autoencoder
(lat.\ 64). \texttt{c}/\texttt{t} denote cis/trans orientation; \texttt{W}/\texttt{H}/\texttt{S}
denote the Watson-Crick, Hoogsteen, and sugar edges.}
\label{tab:reconstruction-lw}
\begin{tabular}{@{}lc@{\hspace{2em}}lc@{}}
\toprule
\textbf{LW family} & \textbf{RMSD} & \textbf{LW family} & \textbf{RMSD} \\
\midrule
cWW & 0.039 & tWW & 0.069 \\
cWH & 0.065 & tWH & 0.063 \\
cWS & 0.057 & tWS & 0.062 \\
cHW & 0.069 & tHW & 0.056 \\
cHH & 0.090 & tHH & 0.053 \\
cHS & 0.072 & tHS & 0.038 \\
cSW & 0.062 & tSW & 0.065 \\
cSH & 0.077 & tSH & 0.039 \\
cSS & 0.052 & tSS & 0.056 \\
\bottomrule
\end{tabular}
\end{table}
\FloatBarrier
\begin{figure}[htbp]
    \centering    
    \includegraphics[width=0.98\linewidth]{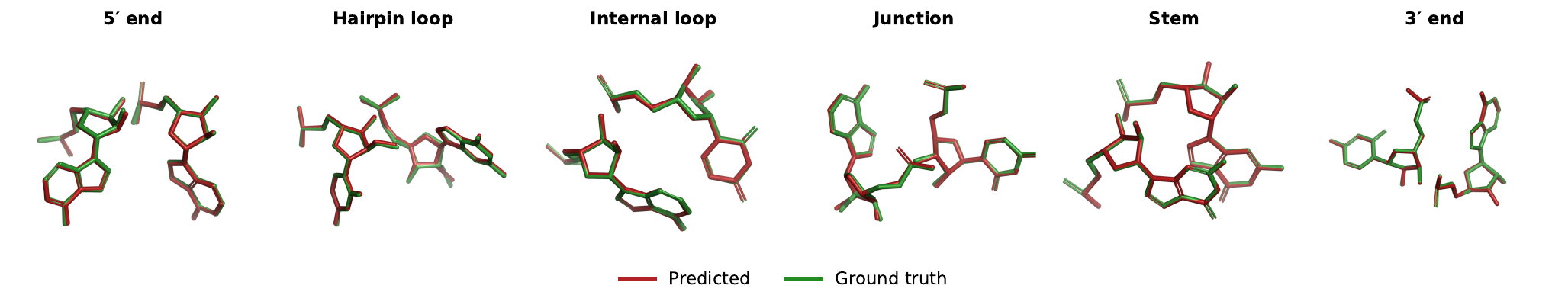}
    \caption{Visualization of ground truth (in green) and  reconstructed (in red) dinucleotides across the 6 secondary structure contexts ($5'$ end, hairpin loop, internal loop, junction, stem, $3'$ end) as defined by Forgi \citep{forgi}}
    \label{fig:recon_dinucleotides}
\end{figure}
\begin{figure}[htbp]
    \centering    
    \includegraphics[width=0.98\linewidth]{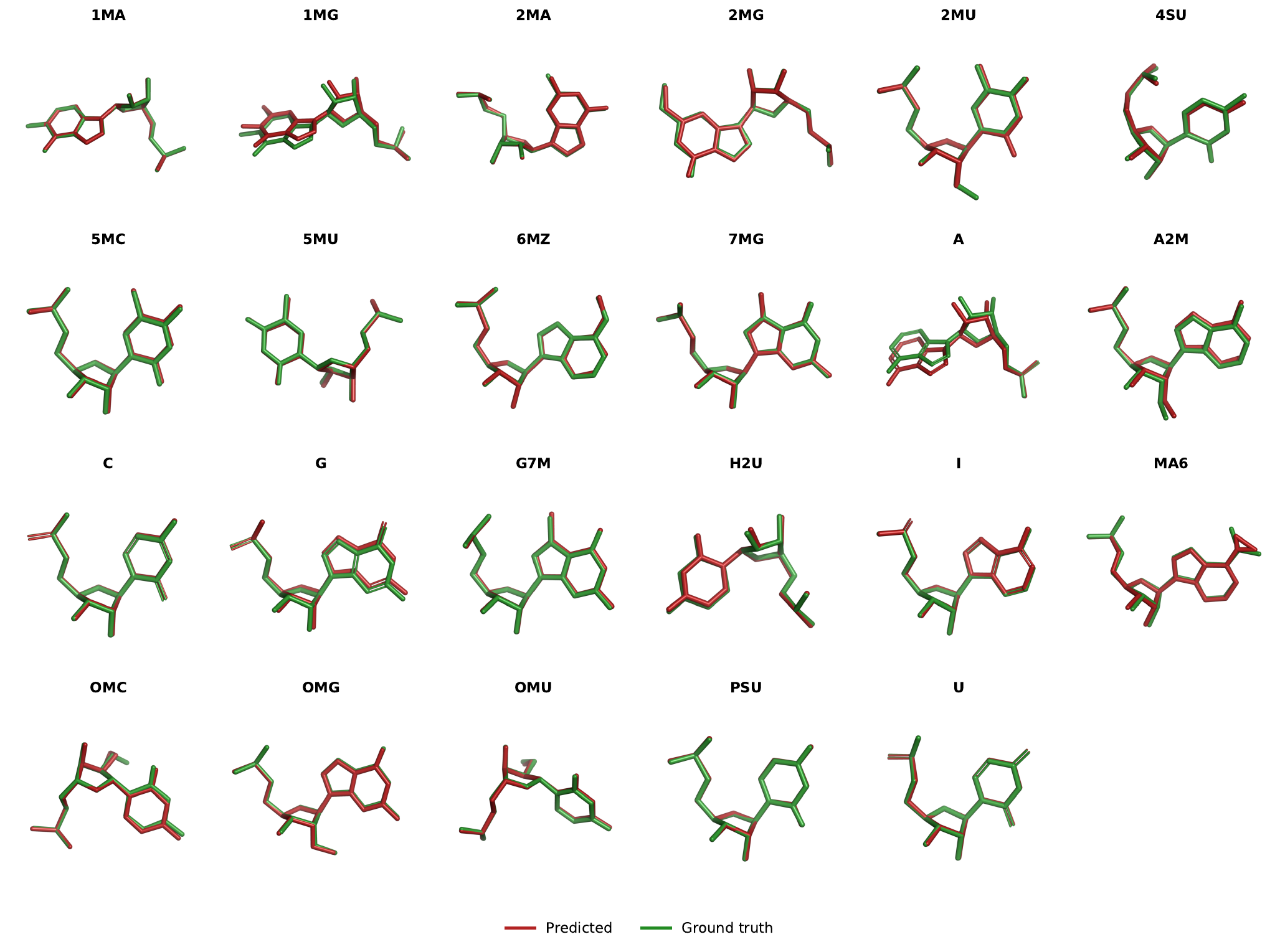}
    \caption{Visualization of ground truth (in green) and  reconstructed (in red) nucleotides across the 23 standard and modified nucleotide types supported by RNAtom37 nomenclature}
    \label{fig:recon_residues}
\end{figure}
\begin{figure}[htbp]
    \centering    
    \includegraphics[width=0.98\linewidth]{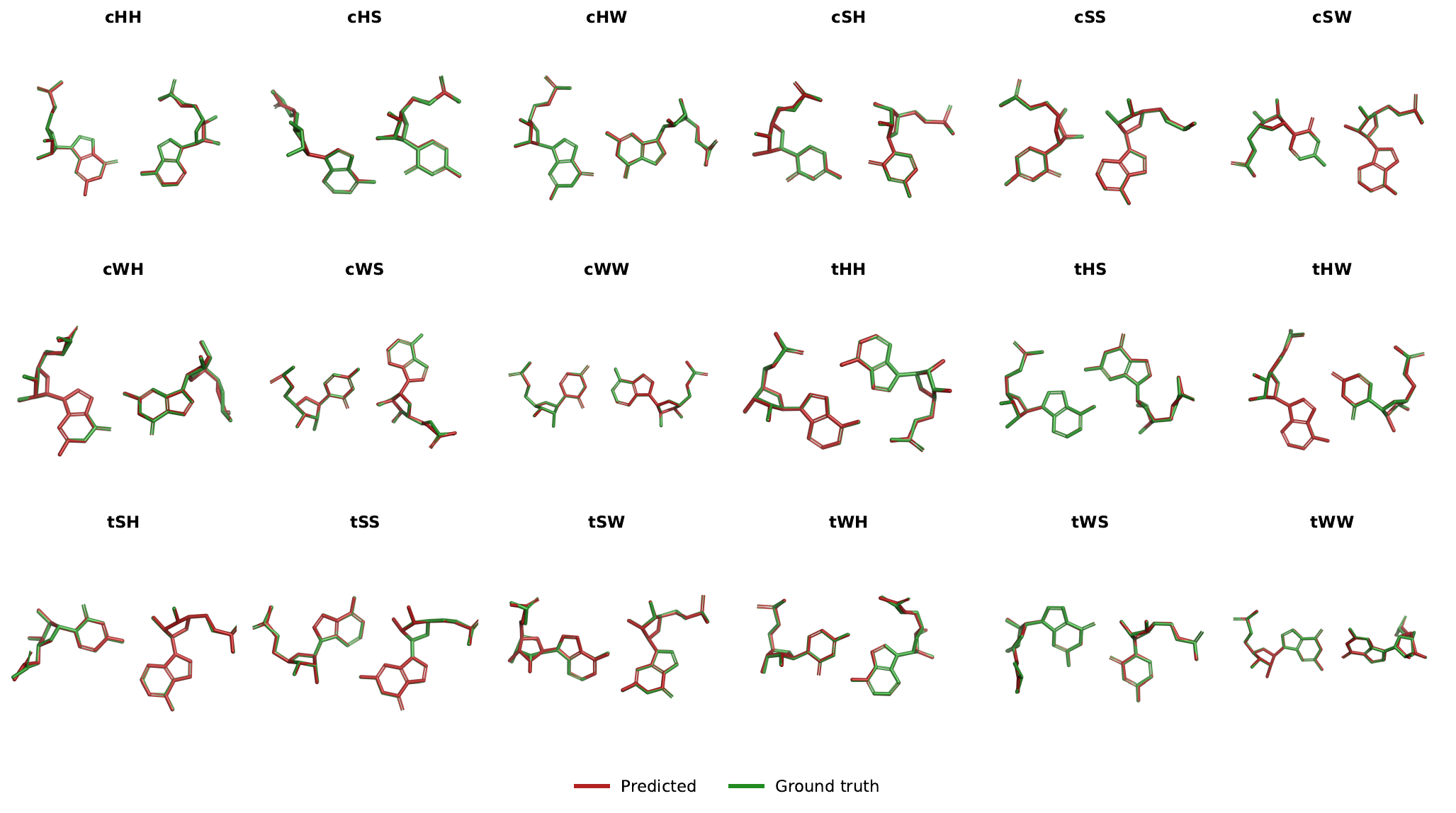}
    \caption{Visualization of ground truth (in green) and  reconstructed (in red) base pairs across the 18 Leontis-Westhof geometric families}
    \label{fig:recon_base_pairs}
\end{figure}
\FloatBarrier
\section{Additional results on latent space exploration}
\label{app:interpretability}

\subsection{{Base-pair latent space exploration}}
\label{app:interpretability:lw}
{For the isostericity probe of Section~\ref{sec:exploring}, we compute for each single structure the continuous IDI as defined in \citet{isostericity}, rather than reading it from the generic Leontis-Westhof family IDI table.}

{To quantify how Leontis-Westhof (LW) families structure the base-pair token space, we clustered class-balanced samples of the test-split base pairs used by the probes ($\leq 500$ pairs per family, 18 families, 8{,}686 pairs, 5 seeds) with $k$-means ($k=18$), without using any label, and measured the agreement of the clusters with LW families and with nucleotide identities (Table~\ref{tab:lw_cluster_agreement}).}

\begin{table}[htbp]
\centering
\caption{{Agreement of label-free $k$-means clusters ($k=18$) of test-split base pairs with Leontis-Westhof (LW) families and nucleotide identities (mean $\pm$ std over 5 seeds). AMI: adjusted mutual information; ARI: adjusted Rand index.}}
\label{tab:lw_cluster_agreement}
\resizebox{\textwidth}{!}{%

\begin{tabular}{lcccc}
\toprule
Representation & AMI with LW families & ARI with LW families & AMI with nucleotide identities & kNN LW agreement ($k=10$) \\
\midrule
RNAcoder tokens (64-d) & $0.85 \pm 0.01$ & $0.74 \pm 0.02$ & $0.21 \pm 0.01$ & 0.985 \\
Raw coordinates, base-pair frame (222-d, \AA) & $0.68 \pm 0.01$ & $0.47 \pm 0.02$ & $0.29 \pm 0.01$ & 0.976 \\
3DNA rigid-body parameters (9-d) & $0.62 \pm 0.01$ & $0.45 \pm 0.03$ & $0.14 \pm 0.01$ & 0.936 \\
\bottomrule
\end{tabular}
}
\end{table}

{As expected from a faithful encoding, local neighborhoods carry the same LW information in tokens and raw coordinates (kNN agreement 0.985 vs 0.976). Globally, however, the token space is organized by LW families much more than the raw coordinates it encodes (AMI 0.85 vs 0.68), and less by nucleotide identity (0.21 vs 0.29). It is this reorganization along hand-crafted LW categories, without any LW term in the loss, that we consider emergent. LW labels only drove the rebalancing of the training sampling, never the supervision.}

\subsection{{Nucleotide latent space and chemical modifications exploration}}
\label{app:interpretability:compositionality}

We detail here the compositionality experiment inspired by \citet{mikolov2013distributed}.
Residue embeddings are L2-normalized, and each residue type $X$ is represented by the
centroid $\mathrm{Emb}(X)$ of its test-set embeddings. Given a chemical modification $m$
and two nucleotide types $X \neq Y$ whose modified forms $X^m$ and $Y^m$ are both
supported by RNAtom37, we compute the analogy vector
$v = \mathrm{Emb}(X^m) - \mathrm{Emb}(X) + \mathrm{Emb}(Y)$ and rank all 23 residue-type
centroids, including those of $X^m$, $X$ and $Y$, by cosine similarity to $v$. We report
the rank of the expected centroid $\mathrm{Emb}(Y^m)$, the cosine similarity
$\cos(v, \mathrm{Emb}(Y^m))$, and the margin
$\cos(v, \mathrm{Emb}(Y^m)) - \max_{Z \neq Y^m} \cos(v, \mathrm{Emb}(Z))$, which is
positive if and only if $Y^m$ is the nearest neighbor of $v$. Three modifications
satisfy this condition: 2$'$-O-methylation (A2M, OMC, OMG, OMU), C5-methylation
(5MC, 5MU) and N1-methylation (1MA, 1MG), yielding 12, 2 and 2 analogies, respectively.
For all 12 2$'$-O-methylation analogies and both C5-methylation analogies, $Y^m$ is the
nearest neighbor of $v$ (Table~\ref{tab:compositionality_with_latom}). For N1-methylation, the
expected target ranks only second or third; we show below that this stems from a
conformational confounder, and that compositionality is recovered once syn and anti
residues are separated.

Because the atom-type target is itself compositional with respect to chemical
modifications (e.g., 2$'$-O-methylation always occupies slot 11 of RNAtom37), the atom
identity loss could directly induce this property. We therefore repeated the experiment
with a variant of RNAcoder trained without $\mathcal{L}_{\text{atom}}$, which is not
required for reconstruction. The compositionality property persists
(Table~\ref{tab:compositionality_without_latom}), showing that it emerges without any supervision
on atom types.

{The compositionality property emerges directly for 2$'$-O-methylations and C5-methylations. We found that the prevalence of the syn conformation among 1MA (N1-methyladenosine) residues introduces a confounding factor. Indeed, 1MA residues are mostly syn (24/39, 62\%), whereas no 1MG residue is (0/21) and only $\sim$9\% of A residues are. For N1-methylation, we therefore performed the nearest neighbor search over 38 centroids: both the centroids of syn X and anti X for nucleotide types X of RNAtom37 having both syn and anti representatives, and the centroid of the residue X when all residues of type X were either syn or anti. When splitting syn and anti residue centroids, the compositionality property holds for N1-methylation.}

\begin{table}[t]
\centering
\caption{{Vector arithmetic $\mathrm{Emb}(X^m)-\mathrm{Emb}(X)+\mathrm{Emb}(Y)$, encoder trained with $\mathcal{L}_{\mathrm{atom}}$: nearest residue-type centroid of the test set.}}
\label{tab:compositionality_with_latom}
\resizebox{\textwidth}{!}{%
\begin{tabular}{lllrrr}
\toprule
{Modification} & {Analogy $X^m - X + Y \to Y^m$} & {Nearest neighbor} & {Rank of $Y^m$} & {$\cos(\mathbf{v}, Y^m)$} & {Margin} \\
\midrule
{2$'$-O-methylation} & {A2M $-$ A $+$ C $\to$ OMC} & {OMC} & {1/23} & {0.982} & {+0.131} \\
{2$'$-O-methylation} & {A2M $-$ A $+$ G $\to$ OMG} & {OMG} & {1/23} & {0.988} & {+0.124} \\
{2$'$-O-methylation} & {A2M $-$ A $+$ U $\to$ OMU} & {OMU} & {1/23} & {0.992} & {+0.110} \\
{2$'$-O-methylation} & {OMC $-$ C $+$ A $\to$ A2M} & {A2M} & {1/23} & {0.982} & {+0.093} \\
{2$'$-O-methylation} & {OMC $-$ C $+$ G $\to$ OMG} & {OMG} & {1/23} & {0.993} & {+0.123} \\
{2$'$-O-methylation} & {OMC $-$ C $+$ U $\to$ OMU} & {OMU} & {1/23} & {0.995} & {+0.120} \\
{2$'$-O-methylation} & {OMG $-$ G $+$ A $\to$ A2M} & {A2M} & {1/23} & {0.978} & {+0.179} \\
{2$'$-O-methylation} & {OMG $-$ G $+$ C $\to$ OMC} & {OMC} & {1/23} & {0.980} & {+0.114} \\
{2$'$-O-methylation} & {OMG $-$ G $+$ U $\to$ OMU} & {OMU} & {1/23} & {0.978} & {+0.119} \\
{2$'$-O-methylation} & {OMU $-$ U $+$ A $\to$ A2M} & {A2M} & {1/23} & {0.983} & {+0.179} \\
{2$'$-O-methylation} & {OMU $-$ U $+$ C $\to$ OMC} & {OMC} & {1/23} & {0.982} & {+0.159} \\
{2$'$-O-methylation} & {OMU $-$ U $+$ G $\to$ OMG} & {OMG} & {1/23} & {0.982} & {+0.112} \\
\midrule
{N1-methylation} & {1MA $-$ A $+$ G $\to$ 1MG} & {\textbf{1MA}} & {2/23} & {0.767} & {-0.051} \\
{N1-methylation} & {1MG $-$ G $+$ A $\to$ 1MA} & {\textbf{6MZ}} & {3/23} & {0.806} & {-0.057} \\
{N1-methylation} & {1MA $-$ A $+$ G $\to$ 1MG (anti only)} & {1MG} & {1/38} & {0.904} & {+0.027} \\
{N1-methylation} & {1MG $-$ G $+$ A $\to$ 1MA (anti only)} & {1MA} & {1/38} & {0.921} & {+0.055} \\
\midrule
{C5-methylation} & {5MC $-$ C $+$ U $\to$ 5MU} & {5MU} & {1/23} & {0.975} & {+0.104} \\
{C5-methylation} & {5MU $-$ U $+$ C $\to$ 5MC} & {5MC} & {1/23} & {0.946} & {+0.107} \\
\bottomrule
\end{tabular}}
\end{table}

\begin{table}[htbp]
\centering
\caption{{Vector arithmetic $\mathrm{Emb}(X^m)-\mathrm{Emb}(X)+\mathrm{Emb}(Y)$, encoder trained without $\mathcal{L}_{\mathrm{atom}}$: nearest residue-type centroid of the test set.}}
\label{tab:compositionality_without_latom}
\resizebox{\textwidth}{!}{%
\begin{tabular}{lllrrr}
\toprule
{Modification} & {Analogy $X^m - X + Y \to Y^m$} & {Nearest neighbor} & {Rank of $Y^m$} & {$\cos(\mathbf{v}, Y^m)$} & {Margin} \\
\midrule
{2$'$-O-methylation} & {A2M $-$ A $+$ C $\to$ OMC} & {OMC} & {1/23} & {0.970} & {+0.122} \\
{2$'$-O-methylation} & {A2M $-$ A $+$ G $\to$ OMG} & {OMG} & {1/23} & {0.974} & {+0.077} \\
{2$'$-O-methylation} & {A2M $-$ A $+$ U $\to$ OMU} & {OMU} & {1/23} & {0.972} & {+0.097} \\
{2$'$-O-methylation} & {OMC $-$ C $+$ A $\to$ A2M} & {A2M} & {1/23} & {0.977} & {+0.120} \\
{2$'$-O-methylation} & {OMC $-$ C $+$ G $\to$ OMG} & {OMG} & {1/23} & {0.979} & {+0.146} \\
{2$'$-O-methylation} & {OMC $-$ C $+$ U $\to$ OMU} & {OMU} & {1/23} & {0.992} & {+0.096} \\
{2$'$-O-methylation} & {OMG $-$ G $+$ A $\to$ A2M} & {A2M} & {1/23} & {0.975} & {+0.096} \\
{2$'$-O-methylation} & {OMG $-$ G $+$ C $\to$ OMC} & {OMC} & {1/23} & {0.968} & {+0.142} \\
{2$'$-O-methylation} & {OMG $-$ G $+$ U $\to$ OMU} & {OMU} & {1/23} & {0.965} & {+0.078} \\
{2$'$-O-methylation} & {OMU $-$ U $+$ A $\to$ A2M} & {A2M} & {1/23} & {0.977} & {+0.174} \\
{2$'$-O-methylation} & {OMU $-$ U $+$ C $\to$ OMC} & {OMC} & {1/23} & {0.985} & {+0.056} \\
{2$'$-O-methylation} & {OMU $-$ U $+$ G $\to$ OMG} & {OMG} & {1/23} & {0.967} & {+0.140} \\
\midrule
{N1-methylation} & {1MA $-$ A $+$ G $\to$ 1MG} & {\textbf{1MA}} & {2/23} & {0.808} & {-0.007} \\
{N1-methylation} & {1MG $-$ G $+$ A $\to$ 1MA} & {\textbf{5MC}} & {5/23} & {0.746} & {-0.121} \\
{N1-methylation} & {1MA $-$ A $+$ G $\to$ 1MG (anti only)} & {1MG} & {1/38} & {0.928} & {+0.077} \\
{N1-methylation} & {1MG $-$ G $+$ A $\to$ 1MA (anti only)} & {1MA} & {1/38} & {0.879} & {+0.016} \\
\midrule
{C5-methylation} & {5MC $-$ C $+$ U $\to$ 5MU} & {5MU} & {1/23} & {0.956} & {+0.087} \\
{C5-methylation} & {5MU $-$ U $+$ C $\to$ 5MC} & {5MC} & {1/23} & {0.941} & {+0.152} \\
\bottomrule
\end{tabular}}
\end{table}

\section{Downstream tasks}
\label{app:downstream-tasks}

\subsection{Technical details}
\label{app:downstream-tasks:technical_details}
\subsubsection{Datasets}
\label{app:downstream-tasks:technical_details:datasets}
We evaluate the tokens produced by our autoencoders on three classification tasks drawn from the RNAglib task library \citep{rnatasks}:
\textbf{RNA-Site}, predicting whether a nucleotide belongs to a small-molecule binding site,
\textbf{RNA-Prot}, predicting whether a nucleotide belongs to a protein-binding interface, {and \textbf{RNA-Ligand}, predicting which ligand group (aminoglycosides, nucleobase-like heteroaromatics, or SAM-like ligands) binds an RNA pocket}.
We use RNAglib's dataset construction and splitting logic without modification; this Appendix summarizes the underlying label definitions
and reports the resulting dataset statistics for reproducibility.

\paragraph{RNA-Site: small-molecule binding-site prediction.}
A nucleotide is labeled positive if any of its heavy atoms lies within $6.0$\,\AA{} of a heavy atom
of a small-molecule ligand satisfying the HARIBOSS filtering criteria \citep{panei2022hariboss}:
molecular weight between $160$ and $1000$\,Da, at least one carbon atom, atomic composition
restricted to $\{\text{C, H, N, O, Br, Cl, F, P, Si, B, Se, S}\}$, and excluding water. Structures are partitioned into connected components (the
same locally-connected structural units used throughout our data pipeline), and a component is
retained only if it contains at least $10$ positively labeled nucleotides and between $15$ and $500$
nucleotides in total. The dataset is built from all RNA-containing PDB structures, and redundancy is then removed with
RNAglib's default post-processing: components are clustered by sequence identity (CD-HIT, $90\%$) and then by
structural similarity (US-align TM-score, $0.8$), and only the highest-resolution component of each cluster is kept. RNAs are clustered by US-align structural
similarity so that near-duplicate structures cannot straddle the train/validation/test boundary.

\paragraph{RNA-Prot: protein-binding interface prediction.}
A nucleotide is labeled positive if any of its heavy atoms lies within $4.0$\,\AA{} of any heavy
atom belonging to a protein chain. Connected components are retained only if they
contain at least one positive and one negative nucleotide, and between $15$ and $500$ nucleotides in
total. The dataset is built using the non-redundant (\texttt{nr}) resolution proposed by \citet{leontis2012nonredundant}, collapsing near-identical
structures to a single representative, following the task's default configuration. Splits are
assigned with the same structure-based clustering as RNA-Site.

\paragraph{RNA-Ligand: pocket-level ligand-group prediction.}
Given the structure of an RNA binding pocket, the model predicts which group of ligands it binds. This is a three-class, graph-level task.
Pockets are built from ligand copies that satisfy the HARIBOSS filter. A copy defines a pocket if at least 6 RNA residues lie within 4.0\,\AA{} of it. The pocket is the set of RNA residues within 8.0\,\AA{} of the copy.
Ligand codes are mapped to curated groups that share a recognition mode: 2-deoxystreptamine aminoglycosides (paromomycin, neomycin, kanamycin, tobramycin, gentamicin), nucleobase-like heteroaromatics (guanine-like nucleobases such as preQ$_1$, flavins and pterins/folates), and SAM-like ligands (SAM, SAH, sinefungin and MTA). Each binding site is kept only once, so non-crystallographic symmetry (NCS) copies, several ribosomes in one asymmetric unit and repeated depositions of the same complex are not counted twice. Two pockets count as the same site when they bind the same ligand group on the same RNA molecule and share at least one contacted position. In addition, no RNA molecule contributes more than 3 sites: when a molecule exceeds this cap, the sites least structurally redundant with the rest of the dataset are kept. Splits are assigned at the level of whole RNA molecules, so that no molecule is shared between train, validation and test. Two molecules are linked if any of these holds: their US-align TM-score, normalized by the longer chain, is at least 0.5; one is a fragment of the other (TM-score normalized by the shorter chain at least 0.7); or they share at least 90\% sequence identity, since TM-scores stay low between near-identical short RNAs.

\paragraph{Dataset statistics.}
Table~\ref{tab:downstream-tasks-stats} reports the resulting dataset sizes. Both binary classification tasks (RNA-Site and RNA-Prot) are
imbalanced toward the negative class; this is why both
tasks default to balanced accuracy rather than raw accuracy as their evaluation metric.

\begin{table}[htbp]
\centering
\caption{Dataset statistics for the three downstream tasks. For RNA-Site and RNA-Prot, counts are
connected structural components; for RNA-Ligand, they are binding pockets (residues within 8.0\,\AA{}
of the ligand), with class sizes aminoglycoside / heteroaromatic / SAM-SAH.}
\label{tab:downstream-tasks-stats}
\resizebox{\textwidth}{!}{%
\begin{tabular}{@{}lcccc@{}}
\toprule
\textbf{Task} & \textbf{Label} &
\begin{tabular}[c]{@{}c@{}}\textbf{\# RNAs / pockets}\\\textbf{(train/val/test)}\end{tabular} &
\textbf{\# Nucleotides} &
\begin{tabular}[c]{@{}c@{}}\textbf{Positive rate /}\\\textbf{class sizes}\end{tabular} \\
\midrule
RNA-Site   & within 6.0\,\AA{} of a ligand        & 137 (96/20/21)    & 10{,}924 & 2{,}414 (22.1\%) \\
RNA-Prot   & within 4.0\,\AA{} of a protein chain & 852 (596/128/128) & 51{,}850 & 24{,}016 (46.3\%) \\
RNA-Ligand & ligand class of the pocket           & 136 (95/22/19)    & 2{,}545  & 46 / 49 / 41 \\
\bottomrule
\end{tabular}
}
\end{table}

\paragraph{Overlap of the downstream datasets with training datasets of the tokenizers}
The datasets of RNAglib, composed of experimental structures from the PDB, overlap with the training sets of the tokenizers, be they RNAcoder, BiHiTo, or RiboSphere. This is not leakage in itself since the tokenizers did not access the labels, only the structures. However, the reconstruction performance of the tokenizers might be inflated on such structures as their ground truth has been seen during training. Therefore, we disclose in Table \ref{tab:tokenizer_test_overlap} the numbers and proportions of RNAs of each RNAglib task's test set that are also part of the training dataset.

\begin{table}[htbp]
\centering
\caption{Downstream test samples whose PDB is in each tokenizer's training set. RNAcoder: union of the training PDBs of its three encoders (2{,}170 for residues and dinucleotides, 1{,}617 for base pairs).}
\label{tab:tokenizer_test_overlap}

\begin{tabular}{lccc}
\toprule
Tokenizer (train PDBs) & RNA-Site & RNA-Prot & RNA-Ligand \\
\midrule
RNAcoder (2253) & 5 / 21 (24\%) & 93 / 128 (73\%) & 12 / 19 (63\%) \\
BiHiTo (3304) & 5 / 21 (24\%) & 43 / 128 (34\%) & 10 / 19 (53\%) \\
RiboSphere (4702) & 12 / 21 (57\%) & 100 / 128 (78\%) & 16 / 19 (84\%) \\
\bottomrule
\end{tabular}
\end{table}

We then report in Table \ref{tab:perf_unseen_rnacoder} the performance metrics of RNAcoder and its baselines on the structures not seen by RNAcoder during its training (some of them have been seen by BiHiTo and RiboSphere; the goal here is to see whether RNAcoder's performance and ranking are preserved) in order to see whether the advantage of having seen the full atomic structure during training translates into an advantage in representation and predictive quality. The RNA-Ligand column (7 pockets) is indicative only. RNAcoder's scores on these unseen subsets are on par with its full-test scores, which suggests that the performance of RNAcoder is not limited to memorized structures.

\begin{table}[htbp]
\centering
\caption{Test performance on RNAs unseen by the RNAcoder tokenizers (mean $\pm$ std over 5 seeds).}
\label{tab:perf_unseen_rnacoder}
\resizebox{\textwidth}{!}{%

\begin{tabular}{lcccccc}
\toprule
Model & \multicolumn{2}{c}{RNA-Site (16/21 RNAs)} & \multicolumn{2}{c}{RNA-Prot (35/128 RNAs)} & \multicolumn{2}{c}{RNA-Ligand (7/19 pockets)} \\
\cmidrule(lr){2-3} \cmidrule(lr){4-5} \cmidrule(lr){6-7}
 & Balanced acc. (\%) & AUC (\%) & Balanced acc. (\%) & AUC (\%) & Balanced acc. (\%) & AUC (\%) \\
\midrule
2.5D graph (GCN) & 71.6 $\pm$ 1.3 & 78.2 $\pm$ 1.5 & 56.6 $\pm$ 1.2 & 57.8 $\pm$ 1.3 & 53.3 $\pm$ 16.3 & 58.1 $\pm$ 9.8 \\
2.5D graph (RGCN) & 72.3 $\pm$ 0.9 & 78.1 $\pm$ 1.8 & 58.5 $\pm$ 1.8 & 63.0 $\pm$ 1.7 & \underline{62.2 $\pm$ 21.8} & \underline{76.9 $\pm$ 18.3} \\
BiHiTo & \underline{77.9 $\pm$ 1.6} & \underline{84.7 $\pm$ 0.8} & 59.7 $\pm$ 1.0 & 63.9 $\pm$ 0.3 & 31.1 $\pm$ 13.0 & 61.9 $\pm$ 17.6 \\
RiboSphere & 75.3 $\pm$ 1.7 & 82.2 $\pm$ 1.4 & 58.2 $\pm$ 0.7 & 61.5 $\pm$ 1.7 & 37.8 $\pm$ 21.8 & 71.5 $\pm$ 18.8 \\
RNAcoder & 73.3 $\pm$ 0.6 & 81.3 $\pm$ 1.1 & \textbf{64.6 $\pm$ 1.3} & \textbf{68.5 $\pm$ 0.6} & 60.0 $\pm$ 5.4 & \textbf{82.6 $\pm$ 4.5} \\
BiHiTo + RNAcoder & \textbf{78.4 $\pm$ 1.5} & \textbf{86.1 $\pm$ 1.2} & \underline{61.7 $\pm$ 1.3} & \underline{66.9 $\pm$ 1.1} & \textbf{64.4 $\pm$ 8.3} & 69.3 $\pm$ 10.7 \\
\bottomrule
\end{tabular}
}
\end{table}

\subsubsection{Training}
\label{app:gnn:training}
All downstream results (RNA-Site, RNA-Prot, RNA-Ligand, and their GCN/RGCN baselines) share the same GNN
backbone, optimizer, and evaluation protocol; only the input node/edge features change between
RNAcoder and the baselines. This Appendix reports the resulting configuration in full.

\paragraph{Architecture.}
All models share the same graph-convolution layer, used either in its relational form (RGCN, \citealp{rgcn}) or in its non-relational form (GCN, \citealp{gcn}). The node features (the $4$-dimensional one-hot nucleotide
identity, or pretrained node tokens) are first mapped to
the hidden width $h$ by a linear layer followed by ReLU and dropout, then passed through $L$
graph-convolution layers, each followed by GraphNorm (which was found to significantly stabilize the training), a ReLU nonlinearity, and
dropout (rate $0.2$). In each layer, the message from node $j$ to node $i$ is $m_{j\to i}=h_j+\mathrm{MLP}_e(e_{ij})$, where $\mathrm{MLP}_e$ is a two-layer MLP projecting the continuous edge feature $e_{ij}$ to the hidden width ($m_{j\to i}=h_j$ when edges carry no feature). Messages are averaged over the neighbors of $i$ within each relation $r$, giving $u_{i,r}$, and the node is updated as $h_i'=W_{\text{self}}h_i+W_{\text{rel}}[u_{i,1};\dots;u_{i,R}]$.
\textit{RGCN} uses one relation per edge type. In RNAcoder graphs, $R=3$ (base pair, $5'\!\to\!3'$ and $3'\!\to\!5'$ backbone) and $e_{ij}$ is the base-pair or dinucleotide token; the same three relations are used with hand-crafted edge features for the 3DNA/NtC and Geometric-descriptor baselines described in \ref{app:gnn:ablations}, and without edge features for BiHiTo and RiboSphere, whose tokens are node features only. In the 2.5D RGCN baseline and in the RNAcoder residues + LW edges baseline, $R=20$ (the 18 Leontis-Westhof types and the two backbone directions) and edges carry no feature, only their relation.
\textit{GCN} collapses all edges into a single relation ($R=1$), so that edge types can only enter through edge features: for the 2.5D GCN baseline, $e_{ij}$ is the one-hot encoding of the 20 edge types. For the nucleotide-level tasks (RNA-Site and RNA-Prot), every node's
final hidden state is passed through a linear classifier head (width $h \to 1$) followed by a
sigmoid to produce one binding probability per nucleotide. For the graph-level RNA-Ligand task, the final
node states are mean-pooled over the pocket, and the pooled vector is passed through a linear head
(width $h \to 3$) followed by a softmax over the three ligand groups.

\paragraph{GNN Hyperparameters}{To ensure that every model is compared at its own best capacity rather than at a shared,
possibly favorable-to-one configuration, the GNN hyperparameters were selected by an identical,
standardized architecture search, repeated independently for every (task, model) combination:
3 tasks (RNA-Site, RNA-Prot, RNA-Ligand) $\times$ 9 models (GCN and RGCN on the 2.5D graph, RNAcoder,
RGCN on RiboSphere embeddings, RGCN on BiHiTo embeddings, hybrid BiHiTo + RNAcoder model, RNAcoder + LW edges, RNAcoder + 3DNA/NtC edge features, Geometric descriptors). For each combination, we sweep the
hidden width $h$, the number of message-passing layers $L$ and the learning rate. For all tasks and models, the grid is the full factorial
$h\in\{32,128,256\}\times L\in\{2,4,6\}\times\text{lr}\in\{10^{-4},10^{-3}\}$ ($18$
configurations).}
For every run, we record the peak validation balanced accuracy over the $500$ epochs (and the last for RNA-Ligand because of its distinct selection rule; see Optimization below). The selected configuration is the one maximizing this peak averaged over the $3$ seeds. Test data plays no role
in the selection. The selected configurations, reported in Table~\ref{tab:gnn_hyperparameters},
are then evaluated with $5$ seeds: seeds $0$--$2$ are the architecture-search runs themselves
(identical experiments), and seeds $3$ and $4$ are trained additionally with the same protocol.
All other hyperparameters are shared across models and tasks.

\begin{table}[htbp]
\centering
\caption{GNN hyperparameters selected by the architecture search (mean peak validation balanced
accuracy over 3 seeds) for each task and model, used in Table~\ref{tab:rnacoder_benchmark}.
$h$: hidden width; $L$: number of message-passing layers.}
\label{tab:gnn_hyperparameters}
\begin{tabular}{llccc}
\toprule
Task & Model & $h$ & $L$ & Learning rate \\
\midrule
\multirow{9}{*}{RNA-Site}
 & 2.5D graph (GCN)  & 32  & 4 & $10^{-3}$ \\
 & 2.5D graph (RGCN) & 128 & 6 & $10^{-4}$ \\
 & RiboSphere        & 32  & 6 & $10^{-3}$ \\
 & {BiHiTo} & {256} & {6} & {$10^{-3}$} \\
 & RNAcoder          & 256 & 6 & $10^{-3}$ \\
 & {RNAcoder residues + LW edges} & {32} & {4} & {$10^{-3}$} \\
 & {RNAcoder residues + 3DNA/NtC} & {32} & {6} & {$10^{-3}$} \\
 & {BiHiTo + RNAcoder} & {128} & {6} & {$10^{-3}$} \\
 & {Geometric descriptors} & {128} & {6} & {$10^{-3}$} \\
\midrule
\multirow{9}{*}{RNA-Prot}
 & 2.5D graph (GCN)  & 256 & 6 & $10^{-4}$ \\
 & 2.5D graph (RGCN) & 128 & 4 & $10^{-4}$ \\
 & RiboSphere        & 32  & 4 & $10^{-3}$ \\
 & {BiHiTo} & {32} & {6} & {$10^{-4}$} \\
 & RNAcoder          & 256 & 4 & $10^{-4}$ \\
 & {RNAcoder residues + LW edges} & {128} & {4} & {$10^{-4}$} \\
 & {RNAcoder residues + 3DNA/NtC} & {256} & {2} & {$10^{-4}$} \\
 & {BiHiTo + RNAcoder} & {32} & {6} & {$10^{-3}$} \\
 & {Geometric descriptors} & {128} & {4} & {$10^{-4}$} \\
\midrule
\multirow{9}{*}{RNA-Ligand}
 & 2.5D graph (GCN)  & 128 & {6} & $10^{-3}$ \\
 & 2.5D graph (RGCN) & {32} & {6} & {$10^{-3}$} \\
 & RiboSphere        & 128 & {6} & $10^{-3}$ \\
 & {BiHiTo} & {256} & {4} & {$10^{-4}$} \\
 & RNAcoder          & {128} & {2} & $10^{-4}$ \\
 & {RNAcoder residues + LW edges} & {32} & {2} & {$10^{-3}$} \\
 & {RNAcoder residues + 3DNA/NtC} & {128} & {6} & {$10^{-3}$} \\
 & {BiHiTo + RNAcoder} & {128} & {2} & {$10^{-3}$} \\
 & {Geometric descriptors} & {32} & {4} & {$10^{-3}$} \\
\bottomrule
\end{tabular}
\end{table}

\paragraph{Optimization.}
{We use the Adam optimizer with no weight decay, and a constant learning-rate schedule (no warmup or annealing), with a batch size of $16$ RNAs.} Models are trained for up to $500$ epochs. {The checkpoint with the best validation balanced accuracy is restored for test-set evaluation for RNA-Site and RNA-Prot, and the last epoch's checkpoint is selected for RNA-Ligand because the smaller size of this dataset induces noisy training dynamics and a risk of selecting isolated peaks when choosing the checkpoints on best validation balanced accuracy.} For RNA-Ligand, the loss is the (unweighted) cross-entropy on the three-class pocket logits. For RNA-Site and RNA-Prot, the loss is binary cross-entropy on the per-nucleotide logits, with the positive class reweighted by the fixed ratio of negative to positive nucleotides in the whole task dataset (to counteract the class imbalance reported in Appendix~\ref{app:downstream-tasks:technical_details:datasets}).

\paragraph{Evaluation and reporting.}
We report test-set AUC (\texttt{sklearn.metrics.roc\_auc\_score}) and balanced accuracy
(\texttt{sklearn.metrics.balanced\_accuracy\_score}). For nucleotide-level prediction tasks (RNA-Site and RNA-Prot), metrics are computed at the RNA-level and then averaged across all RNAs, in order to mimic a virtual screening setting in which drug discovery teams are generally interested in ranking candidate binding sites within a specific target RNA. Metrics are averaged over $5$ random seeds (mean $\pm$ standard deviation across seeds); seeds
control model initialization and minibatch ordering only; splits are fixed (Appendix~\ref{app:downstream-tasks}).
Each run trains on a single NVIDIA V100, H100, A40, or P100 GPU.

\subsubsection{{Ablations}}
\label{app:gnn:ablations}
{\paragraph{RNAcoder residues + 3DNA/NtC edges.} Nodes carry the 32-d RNAcoder residue tokens. Edges carry a 103-d vector made of two disjoint blocks, so that the two edge kinds never share a coordinate. Each directed base-pair edge $u\to v$ fills the first block with the six 3DNA base-pair parameters (shear, stretch, stagger, buckle, propeller, opening; \citealp{3dna}), computed with 3DNA v2.4 in the standard reference frames of \citet{olson2001standard}, with $u$ as strand I. Each $5'\!\to\!3'$ backbone edge fills the second block with a one-hot encoding of its NtC class (96 classes plus the ``not assigned'' class NANT; \citealp{vcerny2020unified}), assigned with the DNATCO library \texttt{libLLKA}. All features are computed from the same heavy-atom coordinates as the RNAcoder tokens.}

{\paragraph{Geometric descriptors.} This baseline replaces every RNAcoder token by hand-crafted local geometry of the same dimension (32-d nodes, 64-d edges), without any categorical structural annotation (no Leontis-Westhof family, no NtC class). \emph{Node features} (32-d) are the one-hot nucleotide identity (4-d, as in the 2.5D baselines), the sine and cosine of the backbone torsions $\alpha,\beta,\gamma,\delta,\epsilon,\zeta$, of the glycosidic torsion $\chi$ and of the pseudo-torsions $\eta,\theta$ (18-d), and of the five endocyclic sugar torsions $\nu_0,\dots,\nu_4$ (10-d); an unavailable angle is encoded as $(0,0)$. \emph{Edge features} (64-d) are computed by a single featurizer for base-pair and backbone edges $u\to v$, using 3DNA standard base frames fitted on the ring atoms \citep{olson2001standard}: the three rigid-body translations and (as sine and cosine) the three rigid-body rotations of base $v$ relative to base $u$, computed with the CEHS scheme of 3DNA \citep{elhassan1995assessment} (9-d); the origin of base $v$ expressed in the frame of base $u$ (3-d); the relative rotation matrix $R_u^\top R_v$ (9-d); the eRMSD G-vectors of $v$ seen from $u$ and of $u$ seen from $v$ \citep{bottaro2014role} (8-d); the 25 distances between the P, C4$'$, C1$'$, glycosidic N and base-origin points of $u$ and those of $v$ (25-d); and 10 presence bits indicating which of these five points (or frames) exist for $u$ and $v$.}

\subsection{{Performance breakdown by RNA type}}
\label{app:downstream-tasks:family}
We report in Table \ref{tab:per_family} the downstream results (balanced accuracy, \%) of RNAcoder and some of its baselines on RNA-Site and RNA-Prot, broken down by RNA type, for all RNA types represented at least 5 times in the test set. The test set of RNA-Ligand is too small for such a breakdown (RNA-Ligand is a graph-level task). The gains appear fairly balanced across RNA types, although the sample sizes are too modest to draw firm conclusions.

\begin{table}[htbp]
\centering
\caption{Balanced accuracy (\%) per RNA type of the test RNAs (mean over 5 seeds). Only RNA types with at least 5 RNAs are detailed.}
\label{tab:per_family}
\resizebox{\textwidth}{!}{%
\begin{tabular}{llrrrrr}
\toprule
Task & RNA type & $n$ & 2.5D GCN & 2.5D RGCN & Geometric descriptors & RNAcoder \\
\midrule
RNA-Site & all test RNAs & 21 & 70.2 & 70.1 & 68.6 & \textbf{71.0} \\
 & riboswitch & 9 & 64.8 & 65.7 & 65.6 & \textbf{70.1} \\
\midrule
RNA-Prot & all test RNAs & 128 & 57.4 & 60.4 & 64.7 & \textbf{65.6} \\
 & CRISPR RNA & 30 & 56.4 & 61.0 & 67.2 & \textbf{68.6} \\
 & rRNA & 27 & 52.9 & 54.2 & 58.0 & \textbf{59.3} \\
 & other cis-regulatory & 8 & 62.9 & 65.4 & 69.2 & \textbf{69.8} \\
 & snRNA & 6 & 58.7 & 60.6 & 61.6 & \textbf{68.5} \\
 & aptamer & 5 & 62.0 & \textbf{67.5} & 66.5 & 66.3 \\
\bottomrule
\end{tabular}
}
\end{table}

\subsection{{Extension to predicted structures}}
\label{app:gnn:pred_structures}
\subsubsection{{Training RNAcoder on predicted structures}}
\label{app:gnn:pred_structures:train_pred_structures}
In order to extend RNAcoder to predicted structures, we trained the autoencoders on a dataset mixing experimental and predicted structures. We therefore build a dataset composed of one half of experimental structures from the PDB and one half of structures predicted by RhoFold extracted from the COVID and Ribonanza datasets introduced in \cite{beyondsequence}.  To avoid introducing a bias, we designed the training pipeline in such a way that the RNAcoder variant trained on experimental and predicted structures sees exactly as many training samples as the experimental-only variant.

Training on the dataset spanning predicted and experimental structures provided mixed results: on the COVID dataset, it improved the performance compared with the RNAcoder version trained on experimental structures only (Table \ref{sup:tab:harmony_comparison_covid}). On the other hand, on the version of RNA-Site with structures predicted by Boltz-2, the performance was degraded compared with the performance of the RNAcoder trained on experimental structures only (Table \ref{tab:rna_site_boltz_pred}). The experiments might still be confounded in two ways. First, many COVID dataset structures were used for the training of the RNAcoder variant trained on experimental and predicted structures. Second, the training set relies on structures predicted by RhoFold, whereas RNA-Site predicted structures were folded using Boltz-2, which might induce a distribution shift.

\begin{table}[htbp]
\centering
\caption{RNA property prediction, test MCRMSE (lower is better) over 5 seeds.}
\label{sup:tab:harmony_comparison_covid}
\begin{tabular}{lc}
\toprule
Model & COVID \\
\midrule
RNA-FM & 0.591 $\pm$ 0.081 \\
ChebNet (best Beyond Sequence model) & 0.279 $\pm$ 0.007 \\
HARMONY & 0.271 $\pm$ 0.003 \\
\midrule
HARMONY-RNAcoder (ours) (training on experimental and predicted structures) & \textbf{0.252 $\pm$ 0.007} \\
HARMONY-RNAcoder (ours) (training on experimental structures) & 0.257 $\pm$ 0.009 \\
\bottomrule
\end{tabular}
\end{table}
\begin{table}[htbp]
\centering
\caption{RNA-Site trained and tested on Boltz-2 predicted structures, test BA / AUC (\%) over 5 seeds.}
\label{tab:rna_site_boltz_pred}
\begin{tabular}{lcc}
\toprule
Model & Bal. Acc. & AUC \\
\midrule
One-hot + distance RBF & 62.1 $\pm$ 1.3 & 67.9 $\pm$ 1.4 \\
RNAcoder (training on experimental structures) & \textbf{68.1 $\pm$ 1.4} & \textbf{73.9 $\pm$ 1.8} \\
RNAcoder (training on experimental and predicted structures) & 65.3 $\pm$ 1.0 & 70.9 $\pm$ 1.0 \\
BiHiTo & 60.2 $\pm$ 2.2 & 65.3 $\pm$ 1.6 \\
\bottomrule
\end{tabular}
\end{table}

We also wondered whether training on predicted structures could provide an advantage on downstream tasks on experimental structures, beyond predicted structures. Therefore, we compared the performance of the RNAcoder variant trained on the dataset mixing experimental and predicted structures (referred to as PDB+predicted) with the performance of the RNAcoder trained on experimental structures only. However, the RNAcoder variant trained on PDB + predicted has a different graph construction than the graph construction of the RNAcoder trained on experimental structures only: it replaces base-pair edges with distance-based edges because FR3D base-pair annotations are hard to use on predicted structures. In order to fully isolate the impact of training on predicted structures, we therefore compare these two models with a variant of RNAcoder trained on experimental structures only but using distance-based edges instead of base-pair edges. We report the results of this experiment in Table \ref{tab:pred_struct_training}. We find training on predicted structures in addition to experimental structures to improve the performance by a small margin on RNA-Site and RNA-Prot tasks as well as on RNA-Ligand regarding the AUC.

\begin{table}[h]
\centering
\caption{Downstream performance of RNAcoder by graph edge construction and encoder
training set (mean $\pm$ standard deviation over 5 seeds).}
\label{tab:pred_struct_training}
\resizebox{\textwidth}{!}{%
\begin{tabular}{llcccccc}
\toprule
 & & \multicolumn{2}{c}{RNA-Site} & \multicolumn{2}{c}{RNA-Prot} & \multicolumn{2}{c}{RNA-Ligand} \\
\cmidrule(lr){3-4} \cmidrule(lr){5-6} \cmidrule(lr){7-8}
Edges & Training set & Bal. acc. (\%) & AUC (\%) & Bal. acc. (\%) & AUC (\%) & Bal. acc. (\%) & AUC (\%) \\
\midrule
Backbone + base pairs & PDB only            & 71.0 $\pm$ 0.8 & 78.9 $\pm$ 1.0 & 65.6 $\pm$ 0.4 & 70.5 $\pm$ 0.3 & 61.9 $\pm$ 5.9  & 91.2 $\pm$ 1.8 \\
Backbone + distance   & PDB only            & 73.9 $\pm$ 0.9 & 81.7 $\pm$ 0.3 & 64.9 $\pm$ 0.8 & 70.3 $\pm$ 0.6 & 48.6 $\pm$ 11.3 & 73.8 $\pm$ 8.0 \\
Backbone + distance   & PDB + predicted     & 74.6 $\pm$ 1.2 & 82.4 $\pm$ 1.0 & 65.3 $\pm$ 0.5 & 71.0 $\pm$ 0.6 & 46.1 $\pm$ 11.4 & 74.2 $\pm$ 8.7 \\
\bottomrule
\end{tabular}%
}
\end{table}

\subsubsection{{Assessing RNAcoder on predicted structures: RNA-Site}}
\label{app:gnn:pred_structures:rna_site}
{The three models benchmarked (RNAcoder, BiHiTo, and the One-hot + distance RBF baseline) all undergo an identical grid search. The grid is the full factorial
$h\in\{32,128,256\}\times L\in\{4,6\}$ ($6$ configurations). The learning rate is fixed at $10^{-4}$. For every run, we record the peak validation balanced accuracy over the $500$ epochs. The selected configuration is the one maximizing this peak averaged over the $3$ seeds. Test data plays no role in the selection. The selected configurations, reported in Table~\ref{tab:boltz_trainpred_rna_site_hparams}, are then evaluated with $5$ seeds: seeds $0$--$2$ are the architecture-search runs themselves
(identical experiments), and seeds $3$ and $4$ are trained additionally with the same protocol.}
\begin{table}[htbp]
\centering
\caption{{Selected hyperparameters for RNA-Site trained and tested on Boltz-2 predicted structures.}}
\label{tab:boltz_trainpred_rna_site_hparams}
\begin{tabular}{lccc}
\toprule
{Model} & {Hidden dim.} & {Layers} & {Learning rate} \\
\midrule
{One-hot $+$ distance RBF} & {128} & {6} & {$10^{-4}$} \\
{BiHiTo} & {32} & {6} & {$10^{-4}$} \\
{RNAcoder} & {256} & {4} & {$10^{-4}$} \\
\bottomrule
\end{tabular}%
\end{table}

\subsubsection{{Assessing RNAcoder on predicted structures: COVID dataset and HARMONY-RNAcoder}}
\label{app:gnn:pred_structures:harmonycoder}
{We start from HARMONY \citep{harmony}. It combines three views of an RNA: a 3D view, $H_{3D}=f_{3D}(G_{3D})$; a 2D view, $H_{2D}=f_{2D}([X_{nt},H_{3D}],A)$; and a
1D view, $H_{1D}=f_{1D}([X_{seq},H_{2D}])$. A readout $\sigma$ then maps $([H_{3D},H_{2D},H_{1D}])$ to the per-nucleotide targets. We keep the 2D and 1D branches and
the readout as published. We replace only the 3D branch: HARMONY's all-atom EGNN and nucleotide pooling become the RNAcoder residue-graph GNN. Because that GNN
already works at the nucleotide level, its output is used directly as $H_{3D}$ and no pooling step is needed.}
  
{\textit{RNAcoder branch.} We build a residue graph from each RNA's 3D structure. Its edges are backbone edges ($5'\!\to\!3'$ and $3'\!\to\!5'$) and
nucleotide-pair edges between non-consecutive residues that have at least one pair of heavy atoms closer than 4\,\AA. This construction needs no base-pair
annotation. Each node carries the 64-d latent token of its residue. Note that this residue encoder differs from the one used in the rest of the paper only by its latent dimension (64 instead of 32; same architecture and training structures). Each edge carries the 64-d token of its nucleotide pair or dinucleotide. Three pretrained
RNAcoder autoencoders produce these tokens: one for residues, one for nucleotide pairs and one for dinucleotides. Each encoder is an EquiformerV3 with 3
layers, $l_{\max}=2$, $m_{\max}=1$, 2 attention heads and a 5\,\AA{} radius, followed by mean pooling. The encoders were trained only on experimental PDB structures,
and none of them saw a COVID RNA. A token that cannot be computed is replaced by a learned embedding.
The residue tokens first pass through $\mathrm{Linear}(64,128)$, ReLU and dropout. The GNN then applies 6 edge-aware relational graph convolutions (RGCN) of width
128 over 3 relation types: $5'\!\to\!3'$, $3'\!\to\!5'$ and nucleotide pair. The message from residue $j$ to residue $i$ adds a projection of the edge token to the
neighbor state: $m_{j\to i}=h_j+\mathrm{MLP}_e(e_{ij})$, where $\mathrm{MLP}_e$ is $64\!\to\!128\!\to\!128$ with ReLU. Messages are averaged within each relation,
and the node is updated as $h_i'=W_{\text{self}}h_i+W_{\text{rel}}[u_{i,1};u_{i,2};u_{i,3}]$. Each convolution is followed by GraphNorm, ReLU and dropout (0.3) and
is wrapped in a residual connection.}
  
{\textit{2D and 1D branches.} We follow Beyond Sequence's implementation. The 2D branch is a ChebNet with 5 layers, $K=6$, hidden width 512, output width 64 and
dropout 0.3. It runs on the sequence-neighbor plus dot-bracket base-pair graph. Its input is $[X_{nt},H_{3D}]$, where $X_{nt}$ concatenates the one-hot nucleotide identity,
the summed base-pairing probabilities and the normalized count of non-zero probabilities. The 1D branch is an 8-layer Transformer encoder ($d_{\text{model}}=128$, 8
heads, feed-forward width 128). Each position's input concatenates a 64-d nucleotide embedding plus a learned positional encoding with $H_{2D}$. The readout $\sigma$
is $\mathrm{Linear}(128{+}64{+}128,\,128)$, ReLU, $\mathrm{Linear}(128,3)$, predicting reactivity, deg\_Mg\_pH10 and deg\_Mg\_50C.}
  
{\textit{Training.} The model is trained with the RNAcoder encoders frozen using the MCRMSE loss. We use Adam with learning rate $5\times10^{-4}$, no weight decay, no
learning-rate schedule and batch size 96. Training runs for up to 800 epochs with early stopping after 80 epochs without improvement in validation MCRMSE; runs
stopped after 454 to 597 epochs. We evaluate the best-validation checkpoint. The protocol follows Beyond Sequence: an 80/10/10 split redrawn for each seed, per-batch
MCRMSE with evaluation batch size 96, and 5 seeds (0 to 4). We chose the RNAcoder-branch hyperparameters on validation MCRMSE over a 16-configuration grid: learning
rate $\{5\times10^{-4},10^{-3}\}$, dropout $\{0.1,0.3\}$, hidden width $\{128,256\}$ and number of layers $\{6,12\}$. The 2D/1D branches keep Beyond Sequence's
COVID hyperparameters.
}
\end{appendices}

\end{document}